\documentclass[lettersize,journal]{IEEEtran}
\IEEEoverridecommandlockouts
\usepackage{cite}
\usepackage[T1]{fontenc}
\usepackage{graphicx}
\usepackage{amssymb}
\usepackage{amsmath}
\usepackage{amsthm}
\usepackage{subfigure}
\usepackage{stfloats}
\usepackage{microtype}
\usepackage{balance}
\usepackage{url}
\usepackage{array}
\usepackage{booktabs}

\usepackage{amssymb}
\usepackage{amsfonts}
\usepackage{mathrsfs}
\usepackage{xspace}
\usepackage{bm}
\usepackage{upgreek}

\newcommand{\safemath}[2]{\newcommand{#1}{\ensuremath{#2}\xspace}}

\safemath{\bma}{\mathbf{a}}
\safemath{\bmb}{\mathbf{b}}
\safemath{\bmc}{\mathbf{c}}
\safemath{\bmd}{\mathbf{d}}
\safemath{\bme}{\mathbf{e}}
\safemath{\bmf}{\mathbf{f}}
\safemath{\bmg}{\mathbf{g}}
\safemath{\bmh}{\mathbf{h}}
\safemath{\bmi}{\mathbf{i}}
\safemath{\bmj}{\mathbf{j}}
\safemath{\bmk}{\mathbf{k}}
\safemath{\bml}{\mathbf{l}}
\safemath{\bmm}{\mathbf{m}}
\safemath{\bmn}{\mathbf{n}}
\safemath{\bmo}{\mathbf{o}}
\safemath{\bmp}{\mathbf{p}}
\safemath{\bmq}{\mathbf{q}}
\safemath{\bmr}{\mathbf{r}}
\safemath{\bms}{\mathbf{s}}
\safemath{\bmt}{\mathbf{t}}
\safemath{\bmu}{\mathbf{u}}
\safemath{\bmv}{\mathbf{v}}
\safemath{\bmw}{\mathbf{w}}
\safemath{\bmx}{\mathbf{x}}
\safemath{\bmy}{\mathbf{y}}
\safemath{\bmz}{\mathbf{z}}
\safemath{\bmzero}{\mathbf{0}}
\safemath{\bmone}{\mathbf{1}}
\safemath{\Bell}{\ensuremath{\boldsymbol\ell}}

\bmdefine{\biad}{a}
\bmdefine{\bibd}{b}
\bmdefine{\bicd}{c}
\bmdefine{\bidd}{d}
\bmdefine{\bied}{e}
\bmdefine{\bifd}{f}
\bmdefine{\bigd}{g}
\bmdefine{\bihd}{h}
\bmdefine{\biid}{i}
\bmdefine{\bijd}{j}
\bmdefine{\bikd}{k}
\bmdefine{\bild}{l}
\bmdefine{\bimd}{m}
\bmdefine{\bind}{n}
\bmdefine{\biod}{o}
\bmdefine{\bipd}{p}
\bmdefine{\biqd}{q}
\bmdefine{\bird}{r}
\bmdefine{\bisd}{s}
\bmdefine{\bitd}{t}
\bmdefine{\biud}{u}
\bmdefine{\bivd}{v}
\bmdefine{\biwd}{w}
\bmdefine{\bixd}{x}
\bmdefine{\biyd}{y}
\bmdefine{\bizd}{z}

\bmdefine{\bixid}{\xi}
\bmdefine{\bilambdad}{\lambda}
\bmdefine{\bimud}{\mu}
\bmdefine{\bithetad}{\theta}
\bmdefine{\biphid}{\phi}
\bmdefine{\bideltad}{\delta}

\safemath{\bmia}{\biad}
\safemath{\bmib}{\bibd}
\safemath{\bmic}{\bicd}
\safemath{\bmid}{\bidd}
\safemath{\bmie}{\bied}
\safemath{\bmif}{\bifd}
\safemath{\bmig}{\bigd}
\safemath{\bmih}{\bihd}
\safemath{\bmii}{\biid}
\safemath{\bmij}{\bijd}
\safemath{\bmik}{\bikd}
\safemath{\bmil}{\bild}
\safemath{\bmim}{\bimd}
\safemath{\bmin}{\bind}
\safemath{\bmio}{\biod}
\safemath{\bmip}{\bipd}
\safemath{\bmiq}{\biqd}
\safemath{\bmir}{\bird}
\safemath{\bmis}{\bisd}
\safemath{\bmit}{\bitd}
\safemath{\bmiu}{\biud}
\safemath{\bmiv}{\bivd}
\safemath{\bmiw}{\biwd}
\safemath{\bmix}{\bixd}
\safemath{\bmiy}{\biyd}
\safemath{\bmiz}{\bizd}

\safemath{\bmxi}{\bixid}
\safemath{\bmlambda}{\bilambdad}
\safemath{\bmmu}{\bimud}
\safemath{\bmtheta}{\bithetad}
\safemath{\bmphi}{\biphid}
\safemath{\bmdelta}{\bideltad}

\safemath{\bA}{\mathbf{A}}
\safemath{\bB}{\mathbf{B}}
\safemath{\bC}{\mathbf{C}}
\safemath{\bD}{\mathbf{D}}
\safemath{\bE}{\mathbf{E}}
\safemath{\bF}{\mathbf{F}}
\safemath{\bG}{\mathbf{G}}
\safemath{\bH}{\mathbf{H}}
\safemath{\bI}{\mathbf{I}}
\safemath{\bJ}{\mathbf{J}}
\safemath{\bK}{\mathbf{K}}
\safemath{\bL}{\mathbf{L}}
\safemath{\bM}{\mathbf{M}}
\safemath{\bN}{\mathbf{N}}
\safemath{\bO}{\mathbf{O}}
\safemath{\bP}{\mathbf{P}}
\safemath{\bQ}{\mathbf{Q}}
\safemath{\bR}{\mathbf{R}}
\safemath{\bS}{\mathbf{S}}
\safemath{\bT}{\mathbf{T}}
\safemath{\bU}{\mathbf{U}}
\safemath{\bV}{\mathbf{V}}
\safemath{\bW}{\mathbf{W}}
\safemath{\bX}{\mathbf{X}}
\safemath{\bY}{\mathbf{Y}}
\safemath{\bZ}{\mathbf{Z}}

\safemath{\bZero}{\mathbf{0}}
\safemath{\bOne}{\mathbf{1}}
\safemath{\bDelta}{\mathbf{\Delta}}
\safemath{\bLambda}{\mathbf{\UpLambda}}
\safemath{\bPhi}{\mathbf{\Upphi}}
\safemath{\bSigma}{\mathbf{\Upsigma}}
\safemath{\bOmega}{\mathbf{\Upomega}}
\safemath{\bTheta}{\mathbf{\Uptheta}}

\bmdefine{\biAd}{A}
\bmdefine{\biBd}{B}
\bmdefine{\biCd}{C}
\bmdefine{\biDd}{D}
\bmdefine{\biEd}{E}
\bmdefine{\biFd}{F}
\bmdefine{\biGd}{G}
\bmdefine{\biHd}{H}
\bmdefine{\biId}{I}
\bmdefine{\biJd}{J}
\bmdefine{\biKd}{K}
\bmdefine{\biLd}{L}
\bmdefine{\biMd}{M}
\bmdefine{\biOd}{N}
\bmdefine{\biPd}{O}
\bmdefine{\biQd}{P}
\bmdefine{\biRd}{R}
\bmdefine{\biSd}{S}
\bmdefine{\biTd}{T}
\bmdefine{\biUd}{U}
\bmdefine{\biVd}{V}
\bmdefine{\biWd}{W}
\bmdefine{\biXd}{X}
\bmdefine{\biYd}{Y}
\bmdefine{\biZd}{Z}

\bmdefine{\biDelta}{\Delta}
\bmdefine{\biLambda}{\Lambda}
\bmdefine{\biPhi}{\Phi}
\bmdefine{\biSigma}{\Sigma}
\bmdefine{\biOmega}{\Omega}
\bmdefine{\biTheta}{\Theta}

\safemath{\bimA}{\biAd}
\safemath{\bimB}{\biBd}
\safemath{\bimC}{\biCd}
\safemath{\bimD}{\biDd}
\safemath{\bimE}{\biEd}
\safemath{\bimF}{\biFd}
\safemath{\bimG}{\biGd}
\safemath{\bimH}{\biHd}
\safemath{\bimI}{\biId}
\safemath{\bimJ}{\biJd}
\safemath{\bimK}{\biKd}
\safemath{\bimL}{\biLd}
\safemath{\bimM}{\biMd}
\safemath{\bimN}{\biNd}
\safemath{\bimO}{\biOd}
\safemath{\bimP}{\biPd}
\safemath{\bimQ}{\biQd}
\safemath{\bimR}{\biRd}
\safemath{\bimS}{\biSd}
\safemath{\bimT}{\biTd}
\safemath{\bimU}{\biUd}
\safemath{\bimV}{\biVd}
\safemath{\bimW}{\biWd}
\safemath{\bimX}{\biXd}
\safemath{\bimY}{\biYd}
\safemath{\bimZ}{\biZd}

\safemath{\bimDelta}{\biDelta}
\safemath{\bimLambda}{\biLambda}
\safemath{\bimPhi}{\biPhi}
\safemath{\bimSigma}{\biSigma}
\safemath{\bimOmega}{\biOmega}
\safemath{\bimTheta}{\biTheta}

\safemath{\setA}{\mathcal{A}}
\safemath{\setB}{\mathcal{B}}
\safemath{\setC}{\mathcal{C}}
\safemath{\setD}{\mathcal{D}}
\safemath{\setE}{\mathcal{E}}
\safemath{\setF}{\mathcal{F}}
\safemath{\setG}{\mathcal{G}}
\safemath{\setH}{\mathcal{H}}
\safemath{\setI}{\mathcal{I}}
\safemath{\setJ}{\mathcal{J}}
\safemath{\setK}{\mathcal{K}}
\safemath{\setL}{\mathcal{L}}
\safemath{\setM}{\mathcal{M}}
\safemath{\setN}{\mathcal{N}}
\safemath{\setO}{\mathcal{O}}
\safemath{\setP}{\mathcal{P}}
\safemath{\setQ}{\mathcal{Q}}
\safemath{\setR}{\mathcal{R}}
\safemath{\setS}{\mathcal{S}}
\safemath{\setT}{\mathcal{T}}
\safemath{\setU}{\mathcal{U}}
\safemath{\setV}{\mathcal{V}}
\safemath{\setW}{\mathcal{W}}
\safemath{\setX}{\mathcal{X}}
\safemath{\setY}{\mathcal{Y}}
\safemath{\setZ}{\mathcal{Z}}
\safemath{\emptySet}{\varnothing}

\safemath{\colA}{\mathscr{A}}
\safemath{\colB}{\mathscr{B}}
\safemath{\colC}{\mathscr{C}}
\safemath{\colD}{\mathscr{D}}
\safemath{\colE}{\mathscr{E}}
\safemath{\colF}{\mathscr{F}}
\safemath{\colG}{\mathscr{G}}
\safemath{\colH}{\mathscr{H}}
\safemath{\colI}{\mathscr{I}}
\safemath{\colJ}{\mathscr{J}}
\safemath{\colK}{\mathscr{K}}
\safemath{\colL}{\mathscr{L}}
\safemath{\colM}{\mathscr{M}}
\safemath{\colN}{\mathscr{N}}
\safemath{\colO}{\mathscr{O}}
\safemath{\colP}{\mathscr{P}}
\safemath{\colQ}{\mathscr{Q}}
\safemath{\colR}{\mathscr{R}}
\safemath{\colS}{\mathscr{S}}
\safemath{\colT}{\mathscr{T}}
\safemath{\colU}{\mathscr{U}}
\safemath{\colV}{\mathscr{V}}
\safemath{\colW}{\mathscr{W}}
\safemath{\colX}{\mathscr{X}}
\safemath{\colY}{\mathscr{Y}}
\safemath{\colZ}{\mathscr{Z}}

\safemath{\opA}{\mathbb{A}}
\safemath{\opB}{\mathbb{B}}
\safemath{\opC}{\mathbb{C}}
\safemath{\opD}{\mathbb{D}}
\safemath{\opE}{\mathbb{E}}
\safemath{\opF}{\mathbb{F}}
\safemath{\opG}{\mathbb{G}}
\safemath{\opH}{\mathbb{H}}
\safemath{\opI}{\mathbb{I}}
\safemath{\opJ}{\mathbb{J}}
\safemath{\opK}{\mathbb{K}}
\safemath{\opL}{\mathbb{L}}
\safemath{\opM}{\mathbb{M}}
\safemath{\opN}{\mathbb{N}}
\safemath{\opO}{\mathbb{O}}
\safemath{\opP}{\mathbb{P}}
\safemath{\opQ}{\mathbb{Q}}
\safemath{\opR}{\mathbb{R}}
\safemath{\opS}{\mathbb{S}}
\safemath{\opT}{\mathbb{T}}
\safemath{\opU}{\mathbb{U}}
\safemath{\opV}{\mathbb{V}}
\safemath{\opW}{\mathbb{W}}
\safemath{\opX}{\mathbb{X}}
\safemath{\opY}{\mathbb{Y}}
\safemath{\opZ}{\mathbb{Z}}
\safemath{\opZero}{\mathbb{O}}
\safemath{\identityop}{\opI}

\safemath{\veca}{\bma}
\safemath{\vecb}{\bmb}
\safemath{\vecc}{\bmc}
\safemath{\vecd}{\bmd}
\safemath{\vece}{\bme}
\safemath{\vecf}{\bmf}
\safemath{\vecg}{\bmg}
\safemath{\vech}{\bmh}
\safemath{\veci}{\bmi}
\safemath{\vecj}{\bmj}
\safemath{\veck}{\bmk}
\safemath{\vecl}{\bml}
\safemath{\vecm}{\bmm}
\safemath{\vecn}{\bmn}
\safemath{\veco}{\bmo}
\safemath{\vecp}{\bmp}
\safemath{\vecq}{\bmq}
\safemath{\vecr}{\bmr}
\safemath{\vecs}{\bms}
\safemath{\vect}{\bmt}
\safemath{\vecu}{\bmu}
\safemath{\vecv}{\bmv}
\safemath{\vecw}{\bmw}
\safemath{\vecx}{\bmx}
\safemath{\vecy}{\bmy}
\safemath{\vecz}{\bmz}

\safemath{\veczero}{\bmzero}
\safemath{\vecone}{\bmone}
\safemath{\vecxi}{\bmxi}
\safemath{\veclambda}{\bmlambda}
\safemath{\vecmu}{\bmmu}
\safemath{\vectheta}{\bmtheta}
\safemath{\vecphi}{\bmphi}
\safemath{\vecdelta}{\bmdelta}

\safemath{\matA}{\bA}
\safemath{\matB}{\bB}
\safemath{\matC}{\bC}
\safemath{\matD}{\bD}
\safemath{\matE}{\bE}
\safemath{\matF}{\bF}
\safemath{\matG}{\bG}
\safemath{\matH}{\bH}
\safemath{\matI}{\bI}
\safemath{\matJ}{\bJ}
\safemath{\matK}{\bK}
\safemath{\matL}{\bL}
\safemath{\matM}{\bM}
\safemath{\matN}{\bN}
\safemath{\matO}{\bO}
\safemath{\matP}{\bP}
\safemath{\matQ}{\bQ}
\safemath{\matR}{\bR}
\safemath{\matS}{\bS}
\safemath{\matT}{\bT}
\safemath{\matU}{\bU}
\safemath{\matV}{\bV}
\safemath{\matW}{\bW}
\safemath{\matX}{\bX}
\safemath{\matY}{\bY}
\safemath{\matZ}{\bZ}
\safemath{\matzero}{\bmzero}

\safemath{\matDelta}{\bDelta}
\safemath{\matLambda}{\bLambda}
\safemath{\matPhi}{\bPhi}
\safemath{\matSigma}{\bSigma}
\safemath{\matOmega}{\bOmega}
\safemath{\matTheta}{\bTheta}

\safemath{\matidentity}{\matI}
\safemath{\matone}{\matO}

\safemath{\rnda}{A}
\safemath{\rndb}{B}
\safemath{\rndc}{C}
\safemath{\rndd}{D}
\safemath{\rnde}{E}
\safemath{\rndf}{F}
\safemath{\rndg}{G}
\safemath{\rndh}{H}
\safemath{\rndi}{I}
\safemath{\rndj}{J}
\safemath{\rndk}{K}
\safemath{\rndl}{L}
\safemath{\rndm}{M}
\safemath{\rndn}{N}
\safemath{\rndo}{O}
\safemath{\rndp}{P}
\safemath{\rndq}{Q}
\safemath{\rndr}{R}
\safemath{\rnds}{S}
\safemath{\rndt}{T}
\safemath{\rndu}{U}
\safemath{\rndv}{V}
\safemath{\rndw}{W}
\safemath{\rndx}{X}
\safemath{\rndy}{Y}
\safemath{\rndz}{Z}

\safemath{\rveca}{\bimA}
\safemath{\rvecb}{\bimB}
\safemath{\rvecc}{\bimC}
\safemath{\rvecd}{\bimD}
\safemath{\rvece}{\bimE}
\safemath{\rvecf}{\bimF}
\safemath{\rvecg}{\bimG}
\safemath{\rvech}{\bimH}
\safemath{\rveci}{\bimI}
\safemath{\rvecj}{\bimJ}
\safemath{\rveck}{\bimK}
\safemath{\rvecl}{\bimL}
\safemath{\rvecm}{\bimM}
\safemath{\rvecn}{\bimN}
\safemath{\rveco}{\bomO}
\safemath{\rvecp}{\bimP}
\safemath{\rvecq}{\bimQ}
\safemath{\rvecr}{\bimR}
\safemath{\rvecs}{\bimS}
\safemath{\rvect}{\bimT}
\safemath{\rvecu}{\bimU}
\safemath{\rvecv}{\bimV}
\safemath{\rvecw}{\bimW}
\safemath{\rvecx}{\bimX}
\safemath{\rvecy}{\bimY}
\safemath{\rvecz}{\bimZ}

\safemath{\rvecxi}{\bmxi}
\safemath{\rveclambda}{\bmlambda}
\safemath{\rvecmu}{\bmmu}
\safemath{\rvectheta}{\bmtheta}
\safemath{\rvecphi}{\bmphi}

\safemath{\rmatA}{\bimA}
\safemath{\rmatB}{\bimB}
\safemath{\rmatC}{\bimC}
\safemath{\rmatD}{\bimD}
\safemath{\rmatE}{\bimE}
\safemath{\rmatF}{\bimF}
\safemath{\rmatG}{\bimG}
\safemath{\rmatH}{\bimH}
\safemath{\rmatI}{\bimI}
\safemath{\rmatJ}{\bimJ}
\safemath{\rmatK}{\bimK}
\safemath{\rmatL}{\bimL}
\safemath{\rmatM}{\bimM}
\safemath{\rmatN}{\bimN}
\safemath{\rmatO}{\bimO}
\safemath{\rmatP}{\bimP}
\safemath{\rmatQ}{\bimQ}
\safemath{\rmatR}{\bimR}
\safemath{\rmatS}{\bimS}
\safemath{\rmatT}{\bimT}
\safemath{\rmatU}{\bimU}
\safemath{\rmatV}{\bimV}
\safemath{\rmatW}{\bimW}
\safemath{\rmatX}{\bimX}
\safemath{\rmatY}{\bimY}
\safemath{\rmatZ}{\bimZ}

\safemath{\rmatDelta}{\bimDelta}
\safemath{\rmatLambda}{\bimLambda}
\safemath{\rmatPhi}{\bimPhi}
\safemath{\rmatSigma}{\bimSigma}
\safemath{\rmatOmega}{\bimOmega}
\safemath{\rmatTheta}{\bimTheta}

\usepackage{amssymb}
\usepackage{amsfonts}
\usepackage{mathrsfs}
\usepackage{xspace}
\usepackage{bm}
\usepackage{fancyref}
\usepackage{textcomp}

\usepackage{multirow}
\usepackage{stmaryrd}

\newenvironment{textbmatrix}{	\setlength{\arraycolsep}{2.5pt}%
								\left[\begin{matrix}}{\end{matrix}\right]%
								\raisebox{0.08ex}{\vphantom{M}}}

\def\be{\begin{equation}}
\def\ee{\end{equation}}
\def\een{\nonumber \end{equation}}
\def\mat{\begin{bmatrix}}
\def\emat{\end{bmatrix}}
\def\btm{\begin{textbmatrix}}
\def\etm{\end{textbmatrix}}

\def\ba#1\ea{\begin{align}#1\end{align}}
\def\bas#1\eas{\begin{align*}#1\end{align*}}
\def\bs#1\es{\begin{split}#1\end{split}}
\def\bg#1\eg{\begin{gather}#1\end{gather}}
\def\bml#1\eml{\begin{multline}#1\end{multline}}
\def\bi#1\ei{\begin{itemize}#1\end{itemize}}

\newcommand{\lefto}{\mathopen{}\left}

\newcommand{\vecnorm}[1]{\lefto\lVert#1\right\rVert}		

\safemath{\dirac}{\delta}					
\safemath{\krond}{\dirac}					

\safemath{\upto}{\uparrow}
\safemath{\downto}{\downarrow}
\safemath{\iu}{j}							
\safemath{\ev}{\lambda}						
\safemath{\hilseqspace}{l^{2}}				
\newcommand{\banachfunspace}[1]{\setL^{#1}}	
\safemath{\hilfunspace}{\banachfunspace{2}}	

\safemath{\SNR}{\textit{SNR}} 				
\safemath{\PAR}{\textit{PAR}} 				
\safemath{\No}{N_0}							
\safemath{\Es}{E_s}							
\safemath{\Eb}{E_b}							
\safemath{\EbNo}{\frac{\Eb}{\No}}
\safemath{\EsNo}{\frac{\Es}{\No}}

\DeclareMathOperator{\CHop}{\ensuremath{\opH}} 
\safemath{\tvir}{\rndh_{\CHop}}				
\safemath{\tvtf}{\rndl_{\CHop}}				
\safemath{\spf}{\rnds_{\CHop}}				
\safemath{\bff}{H_{\CHop}}					

\safemath{\ircf}{r_{h}}						
\safemath{\tftvcf}{r_{s}}					
\safemath{\tfcf}{r_{l}}						
\safemath{\bfcf}{r_{H}}						

\safemath{\tcorr}{c_h}						
\safemath{\scf}{c_{s}}						
\safemath{\tfcorr}{c_{l}}					
\safemath{\fcorr}{c_{H}}						

\safemath{\mi}{I}							
\safemath{\capacity}{C}						

\safemath{\normal}{\mathcal{N}}			
\safemath{\jpg}{\mathcal{CN}}			
\safemath{\mchain}{\leftrightarrow}		

\safemath{\dB}{\,\mathrm{dB}}
\safemath{\dBm}{\,\mathrm{dBm}}
\safemath{\Hz}{\,\mathrm{Hz}}
\safemath{\kHz}{\,\mathrm{kHz}}
\safemath{\MHz}{\,\mathrm{MHz}}
\safemath{\GHz}{\,\mathrm{GHz}}
\safemath{\s}{\,\mathrm{s}}
\safemath{\ms}{\,\mathrm{ms}}
\safemath{\mus}{\,\mathrm{\text{\textmu}s}}
\safemath{\ns}{\,\mathrm{ns}}
\safemath{\ps}{\,\mathrm{ps}}
\safemath{\meter}{\,\mathrm{m}}
\safemath{\mm}{\,\mathrm{mm}}
\safemath{\cm}{\,\mathrm{cm}}
\safemath{\m}{\,\mathrm{m}}
\safemath{\W}{\,\mathrm{W}}
\safemath{\mW}{\, \mathrm{mW}}
\safemath{\J}{\,\mathrm{J}}
\safemath{\K}{\,\mathrm{K}}
\safemath{\bit}{\,\mathrm{bit}}
\safemath{\nat}{\,\mathrm{nat}}

\safemath{\define}{\triangleq}			

\safemath{\equivalent}{\sim}
\safemath{\distas}{\sim}					
\safemath{\sdiff}{\Delta}				

\safemath{\reals}{\mathbb{R}}
\safemath{\positivereals}{\reals_{+}}
\safemath{\integers}{\mathbb{Z}}
\safemath{\posint}{\integers_{+}}
\safemath{\naturals}{\mathbb{N}}
\safemath{\posnaturals}{\naturals_{+}}
\safemath{\complexset}{\mathbb{C}}
\safemath{\rationals}{\mathbb{Q}}

\newcommand*{\fancyrefapplabelprefix}{app}		
\newcommand*{\fancyrefthmlabelprefix}{thm}		
\newcommand*{\fancyreflemlabelprefix}{lem}		
\newcommand*{\fancyrefcorlabelprefix}{cor}		
\newcommand*{\fancyrefdeflabelprefix}{def}		
\newcommand*{\fancyrefproplabelprefix}{prop}		
\newcommand*{\fancyrefexmpllabelprefix}{exmpl}
\newcommand*{\fancyrefalglabelprefix}{alg}		
\newcommand*{\fancyreftbllabelprefix}{tbl}		

\frefformat{vario}{\fancyrefseclabelprefix}{Sec.~#1}
\frefformat{vario}{\fancyrefthmlabelprefix}{Thm.~#1}
\frefformat{vario}{\fancyreftbllabelprefix}{Tbl.~#1}
\frefformat{vario}{\fancyreflemlabelprefix}{Lem.~#1}
\frefformat{vario}{\fancyrefcorlabelprefix}{Corr.~#1}
\frefformat{vario}{\fancyrefdeflabelprefix}{Def.~#1}
\frefformat{vario}{\fancyreffiglabelprefix}{Fig.~#1}
\frefformat{vario}{\fancyrefapplabelprefix}{App.~#1}
\frefformat{vario}{\fancyrefeqlabelprefix}{(#1)}
\frefformat{vario}{\fancyrefproplabelprefix}{Prop.~#1}
\frefformat{vario}{\fancyrefexmpllabelprefix}{Ex.~#1}
\frefformat{vario}{\fancyrefalglabelprefix}{Alg.~#1}

\newcommand{\WiFi}{\mbox{Wi-Fi}\xspace}

\safemath{\dictab}{[\,\dicta\,\,\dictb\,]}

\safemath{\ysig}{\bmy}
\safemath{\ysighat}{\hat{\ysig}}
\safemath{\ysigdim}{M}
\safemath{\xsig}{\bmx}
\safemath{\xsigdim}{N}
\safemath{\nx}{n_x}
\safemath{\zsig}{\bmz}
\safemath{\zsigdim}{\ysigdim}
\safemath{\rsig}{\bmr}
\safemath{\Adict}{\bA}
\safemath{\Adicttilde}{\widetilde{\Adict}}
\safemath{\Adictdim}{\outputdim\times\xsigdim}
\safemath{\avec}{\bma}
\safemath{\avectilde}{\tilde{\avec}}
\safemath{\Bdict}{\bB}
\safemath{\Bdicttilde}{\widetilde{\Bdict}}
\safemath{\Cdict}{\bC}
\safemath{\cvec}{\bmc}
\safemath{\Ddict}{\bD}
\safemath{\Ddictdim}{\ysigdim\times\xsigdim}
\safemath{\dvec}{\bmd}
\safemath{\Ddicttilde}{\widetilde{\bD}}
\safemath{\Bonb}{\bB}
\safemath{\bvec}{\bmb}
\safemath{\Bonbdim}{\ysigdim\times\ysigdim}
\safemath{\noise}{\bmn}
\safemath{\noisedim}{\ysigim}
\safemath{\err}{\bme}
\safemath{\errdim}{\ysigdim}
\safemath{\errset}{\setE}
\safemath{\nerr}{n_e}
\safemath{\delop}{\bP_\errset}
\safemath{\delopc}{\bP_{{\errset}^c}}

\safemath{\cplxi}{\imath}
\safemath{\cplxj}{\jmath}

\safemath{\dict}{\matD}
\safemath{\inputdim}{N}		
\safemath{\outputdim}{M}		
\safemath{\sparsity}{S}	
\safemath{\inputdimA}{{N_a}}	
\safemath{\inputdimB}{{N_b}}	
\safemath{\elemA}{{n_a}}	
\safemath{\elemB}{{n_b}}	
\safemath{\resA}{\matR_a}	
\safemath{\resB}{\matR_b}	
\safemath{\subD}{\matS} 
\safemath{\subA}{\matS_a} 
\safemath{\subB}{\matS_b} 
\safemath{\dicta}{\matA} 	
\safemath{\dictb}{\matB} 	
\safemath{\hollowS}{H}
\safemath{\hollowA}{H_a}
\safemath{\hollowB}{H_b}
\safemath{\cross}{Z}
\safemath{\coh}{\mu_d}			
\safemath{\coha}{\mu_a}			
\safemath{\cohb}{\mu_b}			
\safemath{\mubs}{\nu}	
\safemath{\cohm}{\mu_m} 
\safemath{\dictset}{\setD}	
\safemath{\dictsetp}{\dictset(\coh,\coha,\cohb)}	
\safemath{\dictsetgen}{\dictset_\text{gen}}
\safemath{\dictsetgenp}{\dictsetgen(\coh)}
\safemath{\dictsetonb}{\dictset_\text{onb}}
\safemath{\dictsetonbp}{\dictsetonb(\coh)}

\safemath{\leftside}{U}
\safemath{\rightsideA}{R_a}
\safemath{\rightsideB}{R_b}

\safemath{\indexS}{\setI_S} 

\safemath{\na}{n_a}			
\safemath{\nb}{n_b}			
\safemath{\coeffa}{p_i}	
\safemath{\coeffb}{q_j}	
\safemath{\seta}{\setP}		
\safemath{\setb}{\setQ}     
\safemath{\setw}{\setW}	
\safemath{\setz}{\setZ}	
\safemath{\cola}{\veca}		
\safemath{\colb}{\vecb}		
\safemath{\cold}{\vecd}		
\safemath{\inputvec}{\vecx} 	
\safemath{\error}{\vece}	
\safemath{\noiseout}{\vecz} 	
\safemath{\inputvecel}{x}
\safemath{\inputveca}{\vecx_a}
\safemath{\inputvecb}{\vecx_b}
\safemath{\outputvec}{\vecy}	
\safemath{\lambdamin}{\lambda_{\mathrm{min}}}

\safemath{\elltwo}{\ell_2}
\safemath{\ellone}{\ell_1}
\safemath{\ellzero}{\ell_0}
\safemath{\ellinf}{\ell_\infty}
\safemath{\ellinftilde}{\ell_{\widetilde\infty}}
\safemath{\licard}{Z(\coh,\coha,\cohb)}
\safemath{\xsol}{\hat{x}}
\safemath{\xbord}{x_b}		
\safemath{\xstat}{x_s}		
\safemath{\xstatLone}{\tilde{x}_s}
\safemath{\order}{\mathcal{O}} 
\safemath{\scales}{\Theta} 
\safemath{\ones}{\mathbf{1}} 
\safemath{\zeroes}{\mathbf{0}} 
\safemath{\thlone}{\kappa(\coh,\cohb)} 
\safemath{\constoneA}{\delta} 
\safemath{\constoneB}{\epsilon} 
\safemath{\nlarge}{L}				   
\safemath{\sumlarge}{S_\nlarge}
\safemath{\maxlarger}{P_\nlarge}	   
\safemath{\Pzero}{\textrm{P0}}	
\safemath{\Pone}{\textrm{P1}}
\safemath{\vecfir}{\vecw}			 
\safemath{\vecsec}{\vecz}
\safemath{\elvecfir}{w}              
\safemath{\elvecsec}{z}				 
\safemath{\nlargefir}{n}
\safemath{\normout}{\gamma}
\safemath{\auxfun}{h}
\safemath{\supp}{\textrm{supp}}

\safemath{\indexa}{\ell}
\safemath{\indexb}{r}
\safemath{\indexc}{i}
\safemath{\indexd}{j}

\safemath{\project}{P}

\safemath{\firstslotset}{\setU_1}  
\safemath{\secondslotset}{\setU_2} 
\safemath{\randomset}{\setS} 

\safemath{\tcsi}{t^{\textnormal{CSI}}}
\safemath{\tanc}{t^{\textnormal{anc}}}
\safemath{\setDcsi}{\setD^{\textnormal{CSI}}}
\safemath{\setDanc}{\setD^{\textnormal{anc}}}
\safemath{\Tc}{T^{\textnormal{c}}}
\safemath{\Ta}{T^{\textnormal{a}}}

\newcommand{\releaseurl}{\url{https://github.com/IIP-Group/wifi-pos-cc-app/}}
\newcommand{\dataseturl}{\url{https://caez.ee.ethz.ch}}
\newcommand{\snifferurl}{\url{https://github.com/IIP-Group/wifi_csi_sniffer}}

\begin{document}

\title{Wi-Fi-Based Positioning: A Channel Charting App}
\author{%
    \IEEEauthorblockN{Frederik Zumegen$^\text{1}$, Fatih \"Ozdemir$^\text{1}$, Olav Tirkkonen$^\text{2}$, and Christoph Studer$^\text{1}$}\\[0.2cm]
    \em $^\textnormal{1}$ETH Zurich; $^\textnormal{2}$Aalto University;  fzumegen@ethz.ch, foezdemir@ethz.ch, olav.tirkkonen@aalto.fi, studer@ethz.ch
    \thanks{This work was funded in part by the Swiss State Secretariat for Education, Research, and Innovation (SERI) under the SwissChips initiative and by the CHIST-ERA grant for the project CHASER (CHIST-ERA-22-WAI-01) through the SNSF grant 20CH21\_218704.}%
\thanks{The authors used Anthropic Claude Opus 5.5 during preparation of this manuscript for language and grammar editing.}
    }

\maketitle

\begin{abstract}
Machine learning (ML) on channel-state information (CSI) acquired by wireless infrastructure promises scalable indoor user positioning.
Existing methods, however, either provide only relative position information or depend on costly reference-positioning infrastructure, which limits large-scale deployment with commodity hardware.
In this paper, we propose a practical end-to-end framework for user positioning that combines channel charting with supervised regularizers and with a scalable data-collection scheme based on commodity \WiFi hardware.
We show the effectiveness of our framework with a smartphone app and 5\,GHz \WiFi infrastructure in an office hallway environment of about 60\,m by 30\,m, where we achieve a mean positioning error of 2.64\,m on a temporally held-out test set.
We publicly release the dataset and the software.
\end{abstract}

\section{Introduction}
Wireless communication infrastructure provides an accessible foundation for wireless sensing applications.
Channel-state information (CSI) collected at access points (APs) provides the high-dimensional data that machine-learning (ML) models can exploit for services such as user positioning and wayfinding; early results in this field are reported in~\cite{yang2013fromRSSItoCSI,wu2013csiIndoorLocal,wang2017indoorLocalDeepLearning}.
Channel charting (CC)~\cite{studer2018cc} is a self-supervised ML framework that extracts spatial representations of the user equipment (UE) from CSI without ground-truth labels, which facilitates large-scale deployment in complex environments.
However, to map these learned representations to real-world coordinates, CC must be complemented by spatial constraints.
Such constraints typically require anchor labels that are difficult or costly to acquire in practice, which limits the scalability of CSI-based positioning methods.

\subsection{Contributions}
We propose a practical and scalable CC application for CSI-based user positioning that relies on commodity \WiFi infrastructure.
Our specific contributions are as follows.
We extend triplet-based CC with three loss terms, two of which use anchor locations, to enable absolute user positioning in large areas.
We obtain anchor labels from users who scan quick-response (QR) codes at frequently visited locations with a smartphone app.
We evaluate our application with real-world CSI measurements from an office-building floor of about 60\,m by 30\,m and demonstrate a mean positioning error of $2.64\,$m for single-shot position estimates on a temporally held-out test set.
We publicly release the large-scale \WiFi CSI dataset at \dataseturl{}, the source code of the CC pipeline and the smartphone app at \releaseurl{}, and the \WiFi CSI sniffer software at \snifferurl.

\begin{figure}[tb]
  \centering
  \includegraphics[width=0.9\columnwidth]{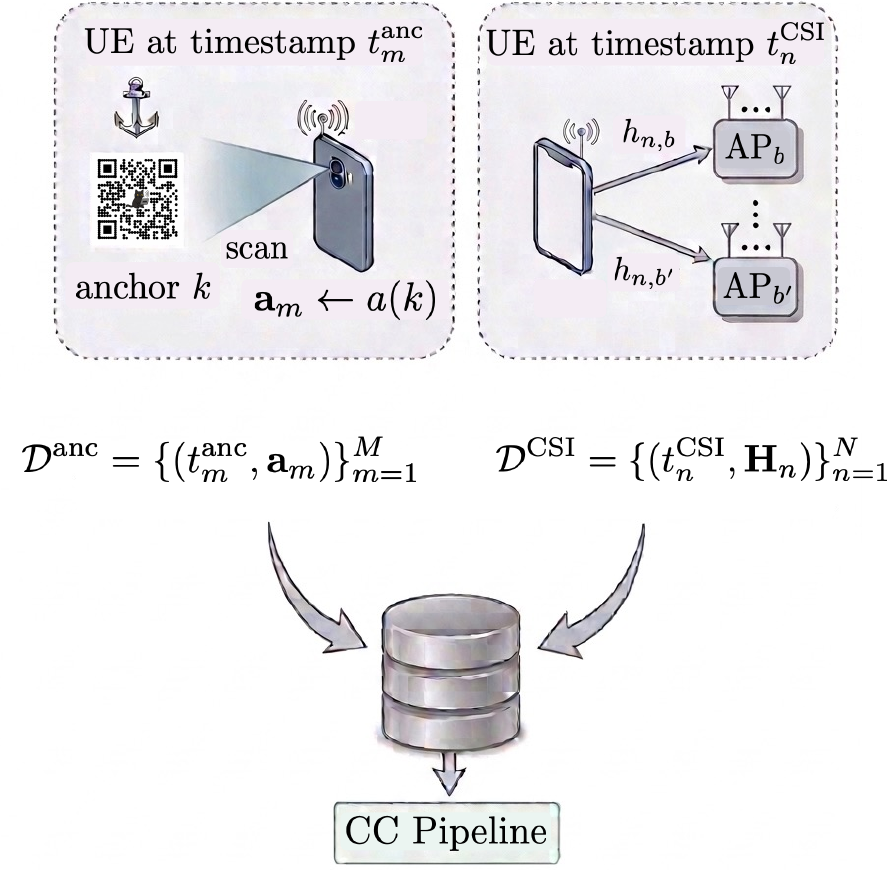}
  \caption{System overview: The user logs an anchor visit by scanning a QR code with the UE (left) while the APs collect CSI from the \WiFi packets transmitted by the UE (right); $h_{n,b}$ and $h_{n,b'}$ depict the channels of CSI sample $n$ between the UE and two of the $B$ APs, AP$_b$ and AP$_{b'}$. The resulting anchor visits dataset $\setDanc$ and CSI dataset $\setDcsi$ are the inputs to the channel charting (CC) pipeline in \fref{fig:cc_pipeline}.}
  \label{fig:overview}
\end{figure}

\subsection{Relevant Prior Art}
\subsubsection{CSI Datasets and Testbeds}
ML-based user positioning relies on CSI data, and we argue that such methods are best developed with real-world instead of synthetic CSI measurements, as in~\cite{dichasus2021,euchner2024espargos,zhang2026WiLocOutdoorWiFiBeaconDataset,wiesmayr2025nvidia5gtestbed}.
In particular, references~\cite{euchner2024espargos} and~\cite{zhang2026WiLocOutdoorWiFiBeaconDataset} provide large CSI datasets measured with commodity \WiFi hardware.
Reference~\cite{euchner2024espargos} uses CSI reports from ESP32 microcontroller boards, and reference~\cite{zhang2026WiLocOutdoorWiFiBeaconDataset} collects CSI at the UE by capturing beacon frames transmitted by commercial off-the-shelf (COTS) \WiFi APs.
In contrast, we use distributed custom \WiFi receivers implemented on a software-defined radio platform, which collect CSI from \WiFi frames transmitted by COTS mobile phones~\cite{zumegen2024wifiCSI}.

\subsubsection{Reference Data for Training}
ML models for user positioning are usually trained with reference data on the user's position.
For example, references~\cite{wiesmayr2025nvidia5gtestbed,euchner2024espargos,dichasus2021} use external reference-positioning systems to collect ground-truth user positions.
References~\cite{Ermolov2023imupos} and~\cite{choi2022sensorAidedWiFiBeaconPos} use data from inertial measurement units to supervise the training of the positioning function.
Reference~\cite{zhao2025lofiVisonAidedLocal} detects the user in camera images and maps the resulting pixel coordinates to user positions with a perspective transformation that is computed from four reference points.
References~\cite{mueller2025neuralpositioningexternalreference,ahadi2026displacementCC} supervise the training of the positioning function with displacement information that is obtained or estimated from internal sensors.
Reference~\cite{junoh2024indoorLocalGANaugment} obtains data on the user's position from Bluetooth Low Energy ranging estimates.
In contrast to these radio-frequency- or sensor-based approaches, we obtain reference information from the user, who moves freely through the environment during CSI data collection and scans QR codes installed at known locations.

\subsubsection{Semi-Supervised Positioning}
The scalability of ML-based user positioning depends on the amount of reference data needed for training.
This dependence motivates \emph{semi-supervised} methods, which learn a positioning function from sparsely labeled CSI data or from a small amount of reference data~\cite{han2024crowdbertSemiSupervPos,xu2025enhancedfingerprintbasedpositioningpractical}.
In contrast, we obtain the labels from users scanning QR codes at known anchor locations, which label fewer than $10\,$\% of the CSI samples in our measurement campaign.

\subsubsection{Channel Charting}
CC in its original form is self-supervised~\cite{studer2018cc}.
In essence, CC maps high-dimensional CSI data to a low-dimensional manifold in which the local proximity of user positions is preserved.
An early semi-supervised algorithm for user positioning that is closely related to CC is proposed in~\cite{pulkkinen2011wifiRSSIisomapSemiSuperv}.
This algorithm maps received-signal-strength measurements to a low-dimensional manifold, which is aligned with real-world coordinates using a subset of labeled measurements.
The loss in~\cite{lei2019siameseNetwCCandPos} is closest to ours and combines a self-supervised pairwise CC loss term with a supervised loss term that fits a labeled subset of samples to known real-world positions.
The pairwise loss term is a parametric Sammon's mapping that is implemented with a Siamese network and trained on all samples.
As in~\cite{lei2019siameseNetwCCandPos}, we train with the self-supervised and supervised loss terms jointly in a single network and training pass.
In contrast, the staged approaches in~\cite{pulkkinen2011wifiRSSIisomapSemiSuperv,stahlke2023timeDistanceApproachCC,taner2025ccRealWorld} first learn an embedding and then fit this embedding to real-world coordinates in a separate calibration step.
Our loss terms for the anchor vicinity and for the velocity limit (see \fref{sec:cc_pipeline}) follow the same idea as the pairwise distance constraints in~\cite{huang2019repConstrainedCC}, which relies on an autoencoder architecture and synthetic data.
Reference~\cite{taner2025ccRealWorld} uses knowledge of the AP locations, line-of-sight (LOS) regions, and the relative AP receive power to align the channel chart with real-world coordinates.
In contrast, our approach requires no knowledge of LOS regions or bounding boxes, which have to be calibrated beforehand, but requires QR codes installed at frequently visited locations.
Our training algorithm builds on the timestamp-based triplet loss from~\cite{Ferrand2020TripletCC}.
In contrast to~\cite{Ferrand2020TripletCC}, we add loss terms that incorporate the reference data from the user's QR-code scans, which aligns the position estimates with real-world coordinates.

\subsection{Notation}
Lowercase boldface letters such as $\bmx$ denote column vectors, and uppercase boldface letters such as $\matH$ denote tensors.
The Euclidean norm of a vector $\bmx$ is $\vecnorm{\bmx}$.
Uppercase calligraphic letters such as $\setA$ denote sets, and $|\setA|$ is the cardinality of the set $\setA$.
The sets of real and complex numbers are $\reals$ and $\complexset$, respectively.
The rectified linear unit (ReLU) is $[x]^+=\max\{x,0\}$ for $x\in\reals$.
A hat marks an estimate, e.g., $\hat{\bmx}$.

\section{System Overview}
\label{sec:framework}
The proposed framework enables user positioning from \WiFi CSI.
We consider an environment in which \WiFi communication between several APs and a UE yields CSI data.
We use a semi-supervised CC algorithm to train an ML model that maps CSI data to user positions in the environment.
This algorithm relies on a small set of known absolute positions, which we call \emph{anchor locations}.
The user logs their presence at these frequently visited locations with their smartphone, which also acts as the transmitting UE.
The result is a scalable application for user positioning with meter-level accuracy.
\fref{fig:overview} illustrates the data collection, which precedes the CC pipeline.

\subsection{Uplink \WiFi CSI}
\label{sec:csi_data}
Several distributed \WiFi sniffers~\cite{zumegen2024wifiCSI} act as passive \WiFi APs that record, detect, and decode \WiFi packets transmitted by the UE.
From the training symbols of each decoded packet, the APs compute an uplink (UL) channel estimate in the orthogonal frequency-division multiplexing (OFDM) domain.
Each sample $n$ of UL \WiFi CSI data is represented by the tensor $\matH_n \in \complexset^{B \times A \times W}$, where $B$ is the number of distributed APs, $A$ is the number of antennas per AP, and $W$ is the number of OFDM subcarriers.
The $N$ collected CSI samples, which we index in the order of their timestamps, form the dataset $\setDcsi=\{(\tcsi_n, \matH_n)\}_{n=1}^N$, where $\tcsi_n$ is the timestamp of sample $n$.
\begin{figure}[tb]
  \includegraphics[width=0.95\columnwidth]{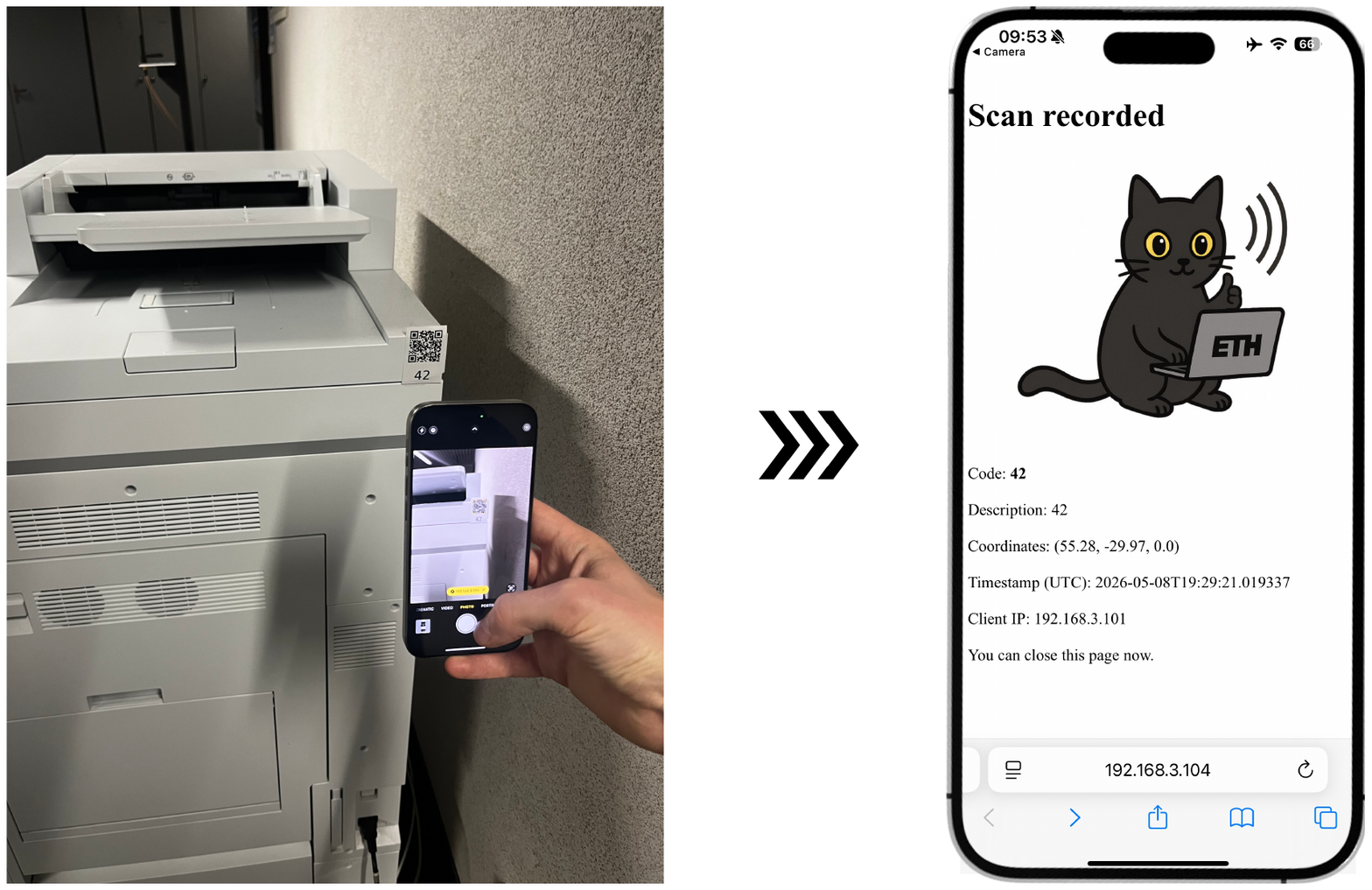}
  \caption{Populating the anchor visits dataset: A \WiFi-connected user scans the QR code installed at an anchor location (here, a printer) with their smartphone (left). The scan opens a confirmation page that shows the logged anchor identifier, anchor coordinates, and timestamp of the visit (right). iPhone image credit: \protect\url{https://www.vecteezy.com/} }
  \label{fig:anchor_scan}
\end{figure}

\subsection{Anchor Visits}
\label{sec:anc_data}
For each anchor location $k$, the function $a(k)\in\reals^D$ gives the known location in absolute $D$-dimensional coordinates, and a unique QR code associated with the identifier $k$ is installed at this location.
The user carries the UE, moves freely through the environment, and occasionally visits anchor locations.
At anchor location $k$, the user scans the installed QR code with the UE, which logs the timestamp of the visit as $\tanc_m$ and the location of the visit as $\bma_m = a(k)$.
The $M$ anchor visits, which we index in the order of their timestamps, form the dataset $\setDanc=\{(\tanc_m, \bma_m)\}_{m=1}^M$.
\fref{fig:anchor_scan} shows the logging procedure.

\section{Channel Charting Pipeline}
\label{sec:cc_pipeline}
\begin{figure}[tb]
  \centering
  \includegraphics[width=\columnwidth]{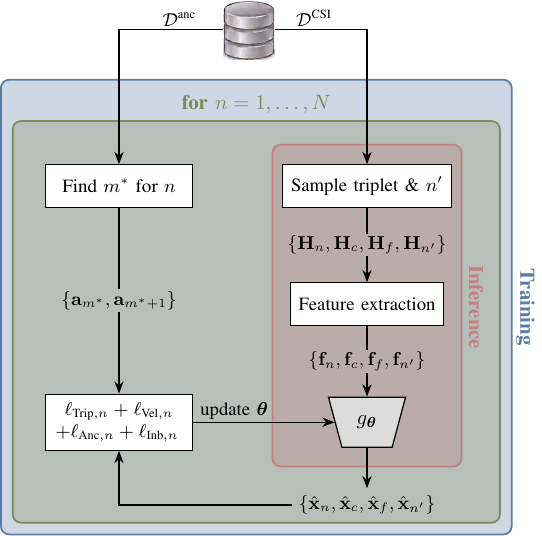}
  \caption{CC pipeline at training time: The UL \WiFi CSI data are processed into CSI feature vectors, from which $g_\bmtheta$ infers position estimates. The semi-supervised training algorithm uses these position estimates and the anchor visits dataset to update the parameters $\bmtheta$.}
  \label{fig:cc_pipeline}
\end{figure}

The CC pipeline in \fref{fig:cc_pipeline} is the core of our framework.
This pipeline trains a positioning function $g_\bmtheta$ that maps UL \WiFi CSI to position estimates $\hat{\bmx} \in \reals^D$ of the user in the environment.
In this work, we focus on two-dimensional user positioning, i.e., $D=2$.
For a CSI feature vector $\bmf_n \in \reals^F$, the positioning function outputs the position estimate $\hat{\bmx}_n=g_\bmtheta(\bmf_n)$.
We implement $g_\bmtheta$ as an ML model with parameters $\bmtheta$, which we train on the CSI dataset $\setDcsi$ from \fref{sec:csi_data} and on the anchor visits dataset $\setDanc$ from \fref{sec:anc_data}.
Our training algorithm is based on the timestamp-based triplet loss~\cite{Ferrand2020TripletCC} and adds three loss components that regularize the position estimates and map them to absolute coordinates.
Two of these three loss components use the known anchor locations, which renders the training algorithm semi-supervised.
We start by introducing the CSI feature vectors that serve as the input to the positioning function~$g_\bmtheta$.
We then detail the four components of the training loss.

\subsection{CSI Features}
\label{sec:csi_features}
We process the CSI data $\{\matH_n\}_{n=1}^N$ of the dataset $\setDcsi$ into CSI feature vectors of dimension $F$, which are the inputs to the positioning function $g_\bmtheta$.
We generate each CSI feature vector $\bmf_n$ by taking the entry-wise absolute values of the OFDM-domain channel estimates $\matH_n$, stacking the resulting tensor into a vector, and normalizing this vector to unit Euclidean norm.
The resulting CSI feature vectors $\{\bmf_n\}_{n=1}^N$ have dimension $F=BAW$.

\subsection{Semi-Supervised Training Procedure}
The training loss for the positioning function $g_{\bmtheta}$ consists of four components.
The base component is the timestamp-based triplet loss.
The remaining three components are as follows:
\begin{itemize}
  \item A velocity-limit loss, which penalizes pairs of position estimates that imply a user velocity above a fixed limit.
  \item An anchor-vicinity mean-squared error (MSE) loss for samples recorded in the temporal vicinity of an anchor visit.
  \item An in-between anchor-area loss for samples recorded between two anchor visits.
\end{itemize}
\fref{tbl:training_loss_components} summarizes the four components, which we detail next.
\begin{table}[!t]
  \centering
  \caption{Training Loss Components}
  \label{tbl:training_loss_components}
  \begin{tabular}{@{}lll@{}}
    \toprule
    Loss & Inputs & Conditions \\
    \midrule
    Timestamp-based triplet &
    $\begin{array}{@{}l@{}}
      \hat{\bmx}_n, \hat{\bmx}_c, \hat{\bmx}_f, \\[0.8ex]
      \tcsi_n, \tcsi_c, \tcsi_f
    \end{array}$ &
    $\begin{array}{@{}l@{}}
      c\in \setC_n \\[0.8ex]
      f\in \{1,\ldots,N\}
    \end{array}$ \\
    \midrule
    Velocity limit &
    $\begin{array}{@{}l@{}}
      \hat{\bmx}_n, \hat{\bmx}_{n^\prime}, \\[0.8ex]
      \tcsi_n, \tcsi_{n^\prime}, v_{\textnormal{max}}
    \end{array}$ &
    $\begin{array}{@{}l@{}}
      n = 1,\ldots,N{-}P \\[0.8ex]
      n^\prime = n + P
    \end{array}$ \\
    \midrule
    Anchor-vicinity MSE &
    $\hat{\bmx}_n, \bma_{m^\ast}$ &
    $n \in \setA_{m^\ast}$ \\
    \midrule
    In-between anchor-area &
    $\begin{array}{@{}l@{}}
      \hat{\bmx}_n, \bmc_n, \\[0.4ex]
      r_n, \epsilon
    \end{array}$ &
    $n \in \setI_{m^\ast}$ \\
    \bottomrule
  \end{tabular}
\end{table}

\subsubsection{Timestamp-Based Triplet Loss}
\label{sec:trip-loss}
The timestamp-based triplet loss is detailed in~\cite{Ferrand2020TripletCC,triplet_cc_tutorial}.
This loss builds on the relationship between elapsed time and user displacement.
CSI samples recorded within a time threshold $\Tc$ of each other likely stem from nearby user positions, whereas CSI samples recorded farther apart in time likely do not.
Accordingly, the squared distance between the position estimates of a temporally close pair of samples, normalized by the dimension $D$, should be smaller than that of a temporally far pair by at least a margin~$\mu$.
The two pairs share one sample, so that three samples form a \emph{triplet}.
The shared sample is the reference sample $n\in\{1,\ldots,N\}$, and all four loss components in \fref{tbl:training_loss_components} are defined relative to this sample.
Hence, in what follows, we describe each loss component as a function of $n$.

For each reference sample $n$, we define the set of close samples
\begin{equation}
  \setC_n=\{n^\prime\in\{1,\ldots,N\}\setminus\{n\}:|\tcsi_n-\tcsi_{n^\prime}| \le \Tc\}.
\end{equation}
If $\setC_n$ is nonempty, then we randomly select a close sample $c\in\setC_n$ and draw a sample $f$ uniformly at random from all $N$ samples, which serves as the far sample, to form the triplet $(n,c,f)$.\footnote{Since $|\setC_n|\ll N$, $f$ lies outside $\setC_n\cup\{n\}$, i.e., is temporally far from $n$, with high probability.}
The timestamp-based triplet loss for this triplet is
\begin{equation}
\begin{split}
  \ell_{\textnormal{Trip},n}(\bmtheta) ={}& \Bigl[
    \tfrac{1}{D}\vecnorm{g_\bmtheta(\bmf_n)-g_\bmtheta(\bmf_c)}^2 \\
  &\quad - \tfrac{1}{D}\vecnorm{g_\bmtheta(\bmf_n)-g_\bmtheta(\bmf_f)}^2 + \mu \Bigr]^+,
\end{split}
\end{equation}
where $\bmf_n$, $\bmf_c$, and $\bmf_f$ are the CSI feature vectors of the reference, close, and far samples, respectively, and $\mu$ is a fixed margin parameter.
As in~\cite{triplet_cc_tutorial}, we normalize the squared distances by~$D$.

\subsubsection{Velocity-Limit Loss}
For each reference sample $n\in\{1,\ldots,N-P\}$, we select the sample $n^\prime=n+P$ with a fixed sample offset $P$.
We then limit the velocity that the position estimates $g_\bmtheta(\bmf_n)$ and $g_\bmtheta(\bmf_{n^\prime})$ imply.
We assume that the velocity of the user does not exceed a fixed limit $v_{\textnormal{max}}$, e.g., $1.5\,$m/s for a walking user.
The velocity-limit loss for the reference sample $n$ is
\begin{equation}
  \ell_{\textnormal{Vel},n}(\bmtheta)=\left[\frac{\vecnorm{g_\bmtheta(\bmf_n)-g_\bmtheta(\bmf_{n^\prime})}}{|\tcsi_n-\tcsi_{n^\prime}|} - v_{\textnormal{max}}\right]^+.
  \label{eq:velocity_loss}
\end{equation}

\subsubsection{Anchor-Vicinity MSE Loss}
\label{sec:anc-loss}
CC by itself yields only a \emph{pseudo}-positioning function because the training uses no reference to absolute coordinates.
Reference~\cite{lei2019siameseNetwCCandPos} shows that CC can be adapted to absolute coordinates with an additional loss term, which fits the outputs of $g_\bmtheta$ for a subset of labeled CSI samples to the corresponding ground-truth user positions.
We use the anchor visits dataset $\setDanc$ as a surrogate for such labeled CSI samples.

To this end, we first associate CSI samples with anchor visits.
For every anchor visit $m\in\{1,\ldots,M\}$, we define the \emph{anchor-vicinity set}
\begin{equation}
  \setA_{m}=\{n\in\{1,\ldots,N\}:\tanc_m-\Ta\le\tcsi_{n}\le\tanc_m\},
  \label{eq:labeled_samples}
\end{equation}
which contains the indices of the CSI samples recorded within a time window of length $\Ta$ before anchor visit $m$.
We label these CSI samples with the location $\bma_m$ of the visited anchor.\footnote{We choose $\Ta$ such that the sets $\setA_m$ do not intersect.}

For a reference sample $n$ that belongs to an anchor-vicinity set, we denote this set by $\setA_{m^\ast}$ and define the anchor-vicinity MSE loss\footnote{The mean of the MSE is taken in \fref{eq:total_loss}.} as
\begin{equation}
  \ell_{\textnormal{Anc},n}(\bmtheta)=\vecnorm{g_\bmtheta(\bmf_n)-\bma_{m^\ast}}^2,
\end{equation}
where $\bma_{m^\ast}$ is the anchor location of anchor visit $m^\ast$.

\subsubsection{In-Between Anchor-Area Loss}
\label{sec:inb-loss}
\begin{figure}[tb]
  \centering
  \includegraphics[width=0.7\columnwidth]{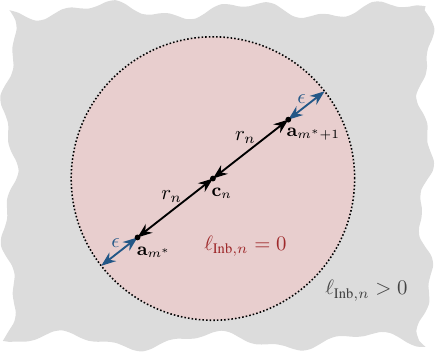}
  \caption{Illustration of the in-between anchor-area loss. For a CSI sample recorded between two anchor visits, the loss penalizes a position estimate that lies outside the circular area (red) between the two anchor locations $\bma_{m^\ast}$ and $\bma_{m^\ast+1}$, whose radius $r_n$ is adjusted by the margin $\epsilon$ (shown here for $\epsilon>0$).}
  \label{fig:area-loss}
\end{figure}

The anchor visits dataset $\setDanc$ enables another supervised loss component, which we call the \emph{in-between anchor-area loss}.
This loss builds on the assumption that the user takes a mostly direct path from one anchor location to the next.
Under this assumption, the user position between two anchor visits likely lies within the circular area whose diameter is the line segment between the two corresponding anchor locations.
\fref{fig:area-loss} illustrates this circular area.

As in \fref{sec:anc-loss}, we first associate CSI samples with anchor visits.
For every $m\in\{1,\ldots,M-1\}$, we define the \emph{in-between set}
\begin{equation}
  \setI_m=\{n\in\{1,\ldots,N\}:\tanc_{m}<\tcsi_{n}<\tanc_{m+1}-\Ta\},
  \label{eq:unlabeled_samples}
\end{equation}
which contains the indices of the CSI samples recorded after anchor visit $m$ and before the time window of the anchor-vicinity set $\setA_{m+1}$.

For a reference sample $n$ that belongs to an in-between set, we denote this set by $\setI_{m^\ast}$ and define the in-between anchor-area loss as
\begin{equation}
  \ell_{\textnormal{Inb},n}(\bmtheta)=\Bigl[\vecnorm{g_\bmtheta(\bmf_n)-\bmc_n}-(r_n+\epsilon)\Bigr]^+
  \label{eq:area_loss}
\end{equation}
with the center $\bmc_n$ and the radius $r_n$ of the circular area given by
\begin{equation}
  \bmc_n=\frac{\bma_{m^\ast}+\bma_{m^\ast+1}}{2}
  \quad\text{and}\quad
  r_n = \frac{\vecnorm{\bma_{m^\ast}-\bma_{m^\ast+1}}}{2},
  \label{eq:area_center_radius}
\end{equation}
respectively.
Here, $\epsilon\in\reals$ is a fixed margin parameter that enlarges ($\epsilon>0$) or shrinks ($\epsilon<0$) the circular area.

\subsubsection{Combined Loss}
During training, we form a total of $K$ triplets as described in \fref{sec:trip-loss}, where we repeatedly select a reference sample $n\in\{1,\ldots,N\}$ with nonempty $\setC_n$.
We denote the reference samples of these $K$ triplets by $\{n_i\}_{i=1}^{K}$.
For each reference sample $n_i$, the combined loss is the weighted sum
\begin{equation}
\begin{split}
  \ell_{n_i}(\bmtheta)
  &=
  \lambda_{\textnormal{Trip}}\,\ell_{\textnormal{Trip},n_i}(\bmtheta)
  +
  \lambda_{\textnormal{Vel}}\,\ell_{\textnormal{Vel},n_i}(\bmtheta)\\
  &+
  \lambda_{\textnormal{Anc}}\,\ell_{\textnormal{Anc},n_i}(\bmtheta)
  +
  \lambda_{\textnormal{Inb}}\,\ell_{\textnormal{Inb},n_i}(\bmtheta),
\end{split}
\end{equation}
where $\lambda_{\textnormal{Trip}}$, $\lambda_{\textnormal{Vel}}$, $\lambda_{\textnormal{Anc}}$, and $\lambda_{\textnormal{Inb}}$ are nonnegative weights.
We set $\ell_{\textnormal{Vel},n}(\bmtheta)=0$ if $n>N-P$, $\ell_{\textnormal{Anc},n}(\bmtheta)=0$ if $n$ belongs to no anchor-vicinity set, and $\ell_{\textnormal{Inb},n}(\bmtheta)=0$ if $n$ belongs to no in-between set.
The training objective is the average of the combined losses over the $K$ triplets and is given by
\begin{equation}
  \ell(\bmtheta)
  =
  \frac{1}{K}\sum_{i=1}^{K}\ell_{n_i}(\bmtheta).
  \label{eq:total_loss}
\end{equation}

\subsection{Neural-Network Architecture and Training}
We implement the positioning function $g_\bmtheta$ as a multi-layer perceptron (MLP) with six fully connected layers of widths $F \to F \to 512 \to 256 \to 128 \to 64 \to D$, ReLU activations and batch normalization on all hidden layers, and a linear output layer.
We implement the training procedure in Python with the PyTorch framework~\cite{paszke2019pytorch}.
We train with mini-batches and the Adam optimizer~\cite{kingma2015adam}, and we reduce the learning rate when the validation loss plateaus.
We set some of the training parameters to fixed values based on experience, which are listed in the upper part of \fref{tbl:training-hyperparameters}.
We tune the remaining training parameters in a hyperparameter optimization (HPO) study with the Optuna framework~\cite{optuna_2019}, which yields the values in the lower part of \fref{tbl:training-hyperparameters}.
Unless stated otherwise, we use the parameters in \fref{tbl:training-hyperparameters} for all results in \fref{sec:results}.
The HPO study comprised $1000$ trials, for each of which we evaluated the mean and the 95th-percentile positioning error on a dedicated validation set.
From the five trials on the resulting Pareto front, we select the central one, which best balances both error metrics.

\section{Results}
\label{sec:results}
We now evaluate our framework with data from a real-world measurement campaign.
We perform two distinct evaluation runs: (i) the test set consists of the first ten minutes of the measurement data, and (ii) the test set is randomly sub-sampled from the measurement data (see \fref{sec:eval-protocol}).
In what follows, we refer to the former as evaluation run \textit{A} and to the latter as evaluation run \textit{B}.

\subsection{Measurement Campaign}
\begin{figure*}[t]
  \centering
  \includegraphics[width=0.7\textwidth]{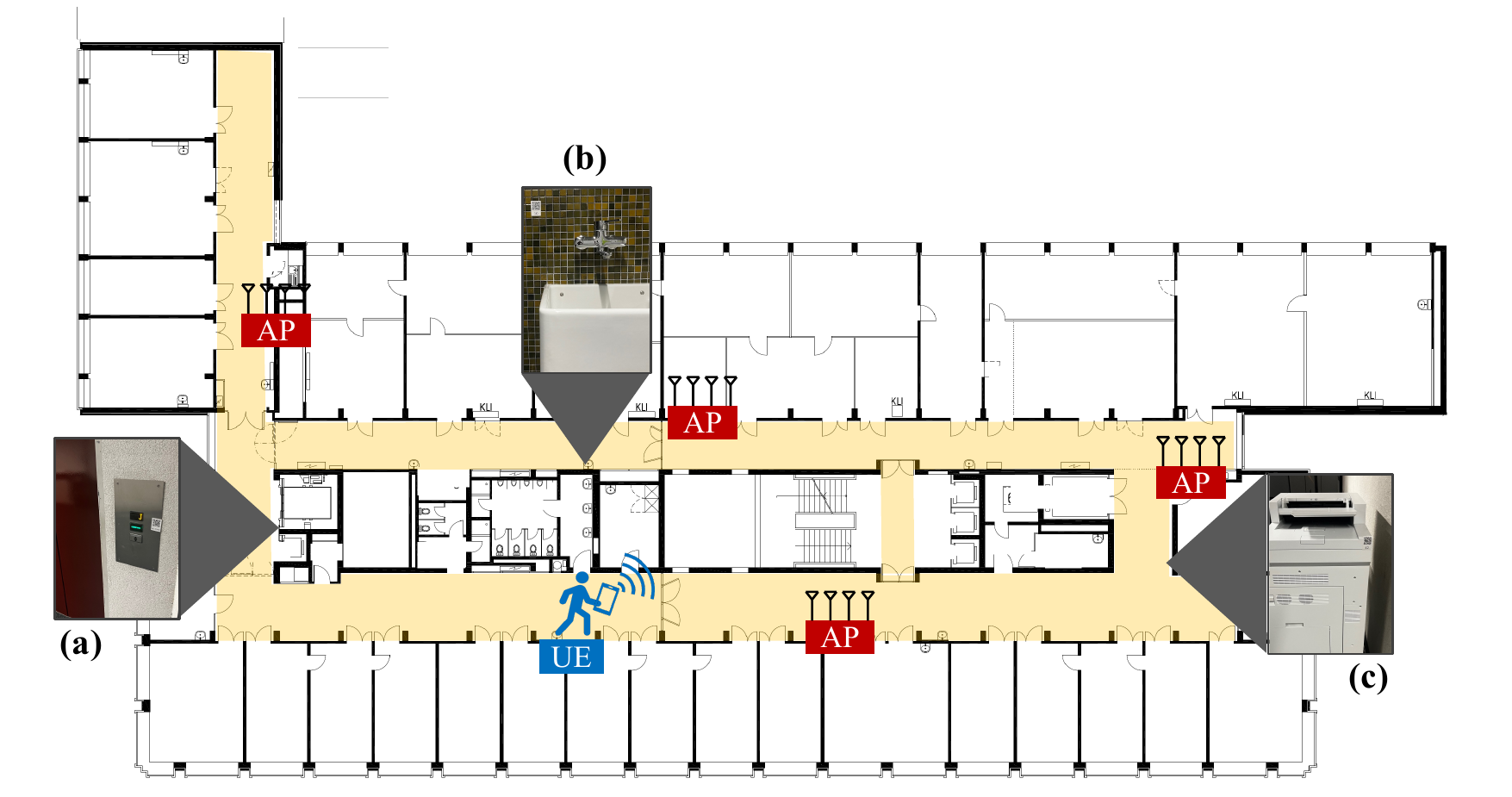}
  \caption{Overview of the measurement campaign: Four \WiFi APs cover the hallways of the institute. A user with the UE moves through the hallways and frequently visits anchor locations, e.g., (a) the elevator, (b) the sink, or (c) the printer. The user logs each visit by scanning a QR code while the APs simultaneously collect CSI data.}
  \label{fig:measurement_overview}
\end{figure*}

We performed a real-world measurement campaign in the hallways of our institute, which yielded the CSI dataset and the anchor visits dataset described in \fref{sec:csi_data} and \fref{sec:anc_data}, respectively.
\fref{fig:measurement_overview} shows the measurement environment and three examples of anchor locations.
\fref{tbl:measurement-parameters} lists the parameters of the measurement campaign.
We process the measured CSI data into CSI feature vectors as described in \fref{sec:csi_features}.

\begin{table}[tb]
  \centering
  \caption{Measurement Campaign Parameters}
  \label{tbl:measurement-parameters}
  \begin{tabular}{@{}p{0.55\columnwidth}p{0.32\columnwidth}@{}}
    \toprule
    Parameter & Value/Description \\
    \midrule
    Area size & $\approx 60\,$m by $30\,$m \\
    \WiFi bandwidth & $40\,$MHz \\
    \WiFi center frequency & $5.23\,$GHz \\
    UE model & Apple iPhone 15 Pro \\
    Number of APs $B$ & 4 \\
    Number of antennas $A$ per AP & 4 \\
    Number of OFDM subcarriers $W$ & 104 \\
    Number of CSI samples $N$ & $126{,}704$ \\
    Number of anchor visits $M$ & $616$ \\
    CSI samples in anchor-vicinity sets & $12{,}298$ \\
    Number of anchor locations & $42$ \\
    Measurement duration & $1\,\text{h}\,45\,\text{min}$ \\
    \bottomrule
  \end{tabular}
\end{table}

\begin{table}[tb]
  \centering
  \caption{Training Parameters}
  \label{tbl:training-hyperparameters}
  \begin{tabular}{@{}p{0.55\columnwidth}p{0.28\columnwidth}@{}}
    \toprule
    Parameter & Value \\
    \midrule
    \multicolumn{2}{@{}l@{}}{\textit{Fixed parameters}} \\
    \midrule
    Number of triplets $K$ & $5\cdot 10^6$ \\
    Initial learning rate & $10^{-3}$ \\
    Velocity limit $v_{\textnormal{max}}$ & $1.5\,$m/s \\
    Time window $\Ta$ & $1.0\,$s \\
    \midrule
    \multicolumn{2}{@{}l@{}}{\textit{Tuned hyperparameters}} \\
    \midrule
    Batch size & $256$ \\
    Time threshold $\Tc$ & $1.456\,$s \\
    Triplet margin $\mu$ & $1.684\,$m$^2$ \\
    Sample offset $P$ & $13$ \\
    In-between anchor-area margin $\epsilon$ & $-0.078\,$m \\
    Weight $\lambda_{\textnormal{Trip}}$ & $0.011$ \\
    Weight $\lambda_{\textnormal{Vel}}$ & $0.025$ \\
    Weight $\lambda_{\textnormal{Anc}}$ & $0.126$ \\
    Weight $\lambda_{\textnormal{Inb}}$ & $1.066$ \\
    \bottomrule
  \end{tabular}
\end{table}

\subsection{Evaluation Protocol}
\label{sec:eval-protocol}
\subsubsection{Dataset Splits}
\begin{figure}[tb]
  \centering
  \includegraphics[width=\columnwidth]{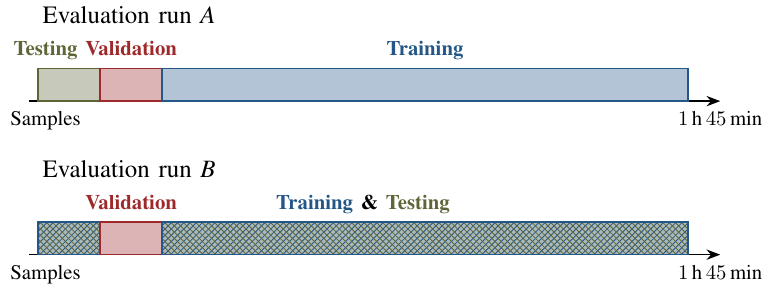}
  \caption{Dataset splits of the two evaluation runs. In evaluation run~\textit{A}, contiguous blocks of the measurement campaign form the test, validation, and training sets. In evaluation run~\textit{B}, the validation set is the same block, and the remaining samples are randomly partitioned into a training set and a test set.}
  \label{fig:evaluation_runs}
\end{figure}

The two evaluation runs differ in how we split the data into a training set, a validation set, and a test set.
In evaluation run \textit{A}, the test set consists of the first ten minutes of the measurement campaign, the validation set consists of the second ten minutes, and the training set consists of the remainder.
In evaluation run \textit{B}, the validation set consists of the same ten minutes as in evaluation run \textit{A}.
The remainder of the measurement campaign is randomly sub-sampled into a test set ($20\,$\%) and a training set ($80\,$\%).
\fref{fig:evaluation_runs} illustrates the dataset splits of both evaluation runs.

\subsubsection{Training and Evaluation}
We train (see \fref{sec:cc_pipeline}) and evaluate separately for each evaluation run.
Both evaluation runs use the training parameters in \fref{tbl:training-hyperparameters} and all $42$ anchor locations of the measurement campaign.
We train for 100 epochs\footnote{In preliminary experiments, the performance mostly plateaued after 100 epochs.} and evaluate the resulting positioning function $g_\bmtheta$.
We measure the positioning performance of $g_\bmtheta$ with the absolute positioning error.
The measurement campaign provides no precisely labeled samples, so that the anchor visits again serve as a surrogate.
We build the anchor-vicinity sets $\setA_m$ from the CSI samples and the anchor visits in the test set as in \fref{eq:labeled_samples}.
The absolute positioning error of a test sample $n\in\setA_{m^\ast}$ is $e_n=\vecnorm{g_\bmtheta(\bmf_n)-\bma_{m^\ast}}$.
We report the mean, the median, and the 95th percentile of $e_n$ over all test samples that belong to an anchor-vicinity set.

\subsection{Positioning Performance}
For both evaluation runs, we apply the trained positioning function to the CSI feature vectors of the test samples.
\fref{fig:channel_chart_overlays} shows the position estimates for evaluation run \textit{A}.
The anchor locations are drawn as triangles whose color encodes their location.
Position estimates of samples that belong to an anchor-vicinity set $\setA_{m^\ast}$ have the color of the corresponding anchor location $\bma_{m^\ast}$.
All other position estimates are gray because no ground-truth position information is available for them.
\fref{tbl:positioning_performance} lists the mean, the median, and the 95th percentile of the absolute positioning error for both evaluation runs.

\subsubsection{Evaluation Run \textit{A}}
The mean and the median positioning error of this evaluation run show that our framework performs well relative to the size of the environment.
The 95th-percentile error indicates a small number of large outliers.
All position estimates are single-shot estimates, i.e., each position estimate is computed from one CSI feature vector.

\subsubsection{Evaluation Run \textit{B}}
The sub-sampled test set of evaluation run \textit{B} yields much lower errors than the temporally held-out test set of evaluation run \textit{A}.
This comparison shows that evaluations on sub-sampled test sets can be optimistic.
A temporally held-out test set, as in evaluation run \textit{A}, better reflects generalization.

\begin{figure}[tb]
  \centering
  \includegraphics[width=0.9\columnwidth]{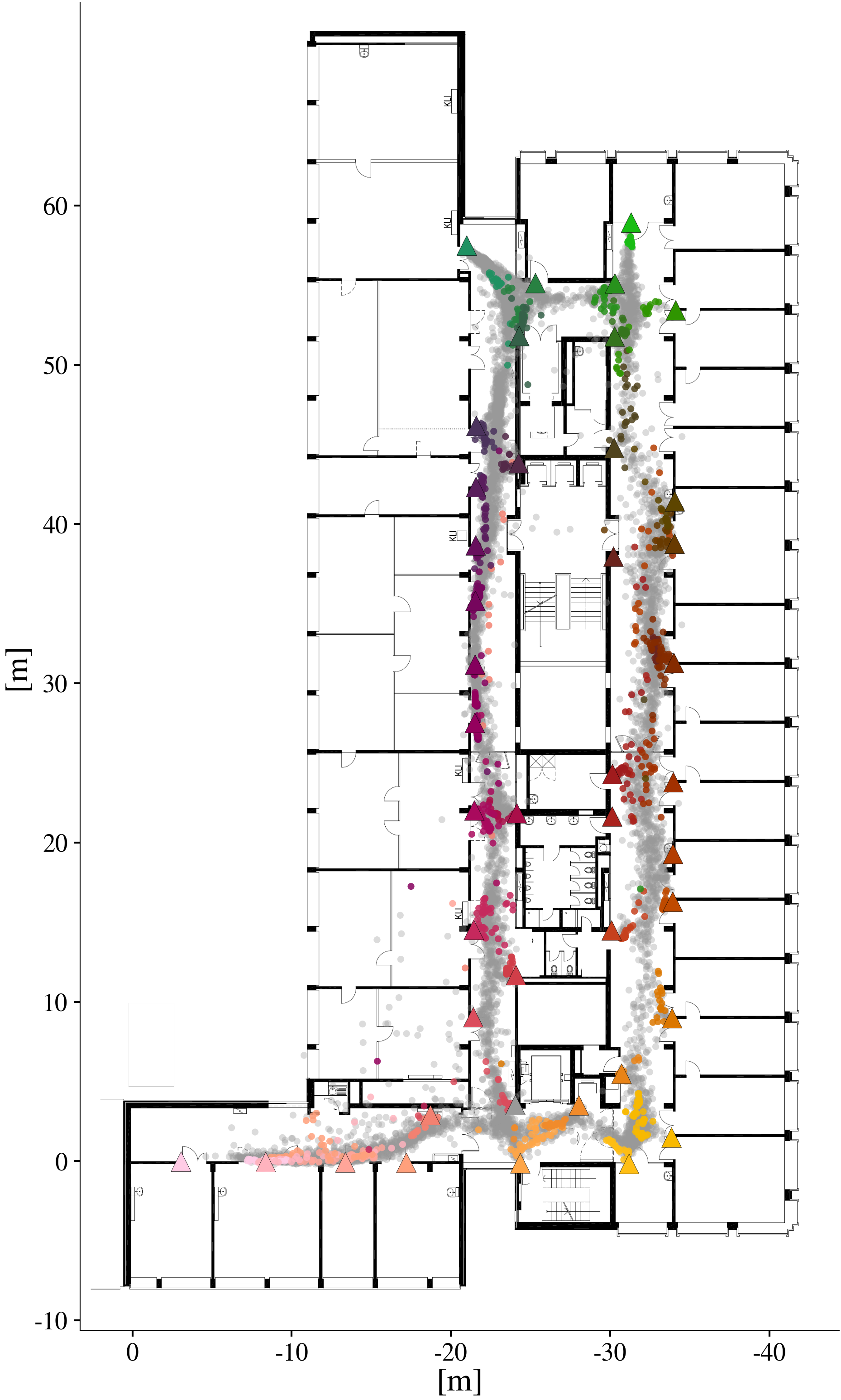}
  \caption{Position estimates for evaluation run \textit{A} (test set: first ten minutes of the measurement campaign), overlaid on the office floor plan and rotated by $90^\circ$ counterclockwise relative to \fref{fig:measurement_overview}. Colored triangles are anchor locations. Colored dots are position estimates for CSI samples that belong to an anchor-vicinity set, and gray dots are position estimates for all other CSI samples.}
  \label{fig:channel_chart_overlays}
  \label{fig:channel_chart_first10}
\end{figure}

\begin{table}[t]
  \caption{Positioning Performance}
  \label{tbl:positioning_performance}
  \centering
  \begin{tabular}{@{}p{0.42\columnwidth}*{3}{>{\centering\arraybackslash}p{0.12\columnwidth}}@{}}
  \toprule
  & Mean & Median & 95\% \\
  \midrule
  \multicolumn{4}{@{}l@{}}{\textit{Ours}} \\
  \midrule
  Evaluation run \textit{A} & 2.64\,m & 1.27\,m & 8.04\,m \\
  Evaluation run \textit{B} & 0.34\,m & 0.06\,m & 0.94\,m \\
  \midrule
  \multicolumn{4}{@{}l@{}}{\textit{Triplet-only}} \\
  \midrule
  Evaluation run \textit{A} & 7.79\,m & 6.59\,m & 17.10\,m \\
  \midrule
  \multicolumn{4}{@{}l@{}}{\textit{Triplet + anchor-vicinity MSE}} \\
  \midrule
  Evaluation run \textit{A} & 2.67\,m & 1.48\,m & 8.31\,m \\
  \bottomrule
  \end{tabular}
\end{table}

\subsection{Ablation Study: Number of Anchor Locations}
\begin{figure}[tb]
  \centering
  \includegraphics[width=0.9\columnwidth]{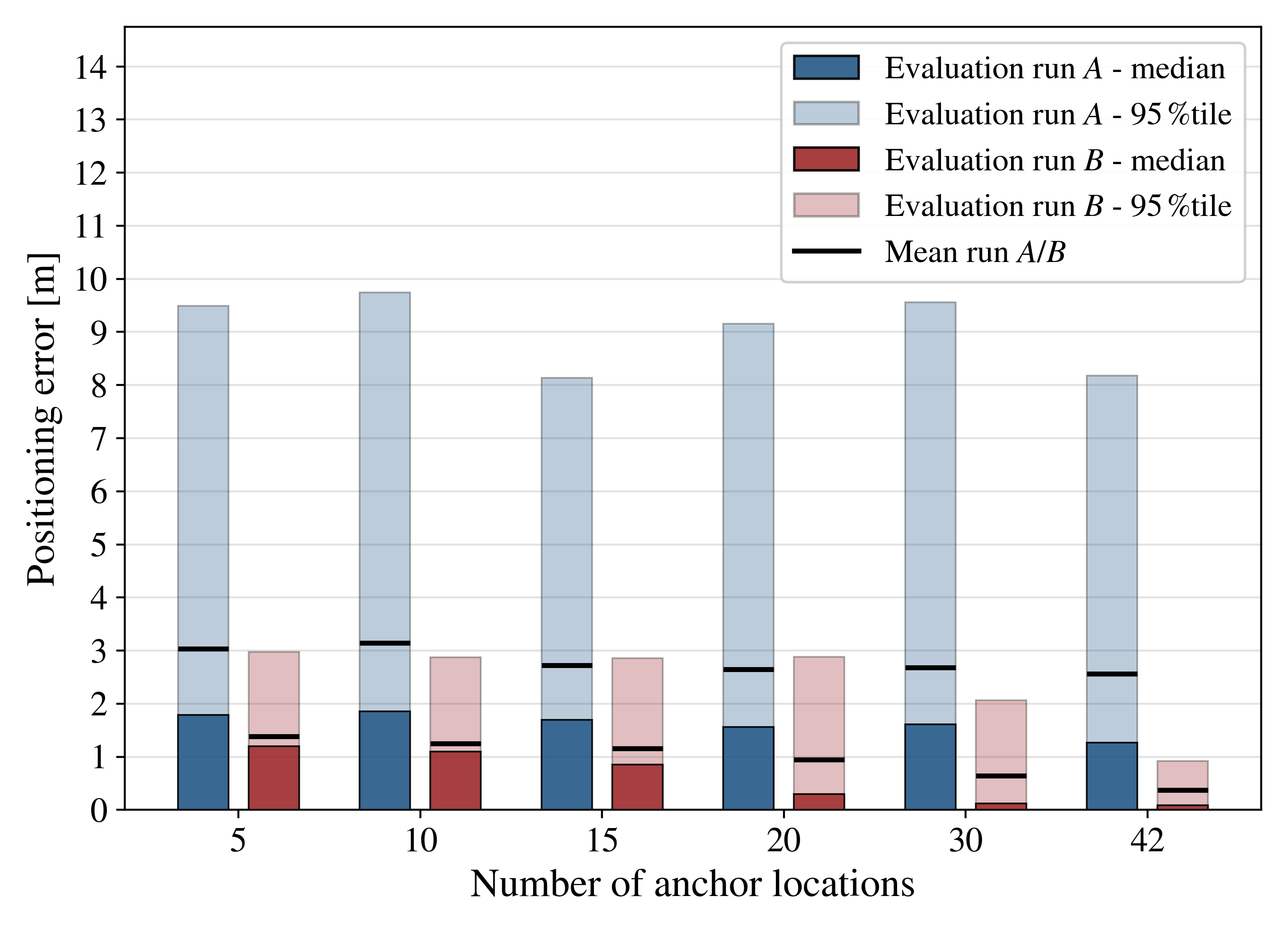}
  \caption{Positioning error versus the number of anchor locations used during training for evaluation runs \textit{A} and \textit{B}. For every number of anchor locations, we evaluate the positioning error at all $42$ anchor locations of the measurement campaign.}
  \label{fig:ablation_num_anchors}
\end{figure}

We now study how the number of anchor locations affects the positioning performance.
To this end, we remove the anchor visits of some anchor locations from the training set, which reduces the number of anchor locations that are available during training.
We train one positioning function $g_\bmtheta$ for each of $42$, $30$, $20$, $15$, $10$, and $5$ anchor locations.
In this ablation study, we train for $50$ epochs instead of the $100$ epochs in \fref{sec:eval-protocol}.
All other training parameters are as in \fref{tbl:training-hyperparameters}.
\fref{fig:ablation_num_anchors} shows the results of the ablation study.
We observe that reducing the number of anchor locations during training degrades positioning performance.
For the temporally held-out test set of evaluation run \textit{A}, this degradation is minor.
With fewer anchor locations, we also evaluate the positioning error at anchor locations that are not associated with any sample in the training set.
Hence, this result suggests that our framework generalizes fairly well to unseen locations.
For the sub-sampled test set of evaluation run \textit{B}, the degradation is more pronounced.

\begin{figure*}[t]
  \centering
  \subfigure[]{
    \includegraphics[width=0.48\textwidth]{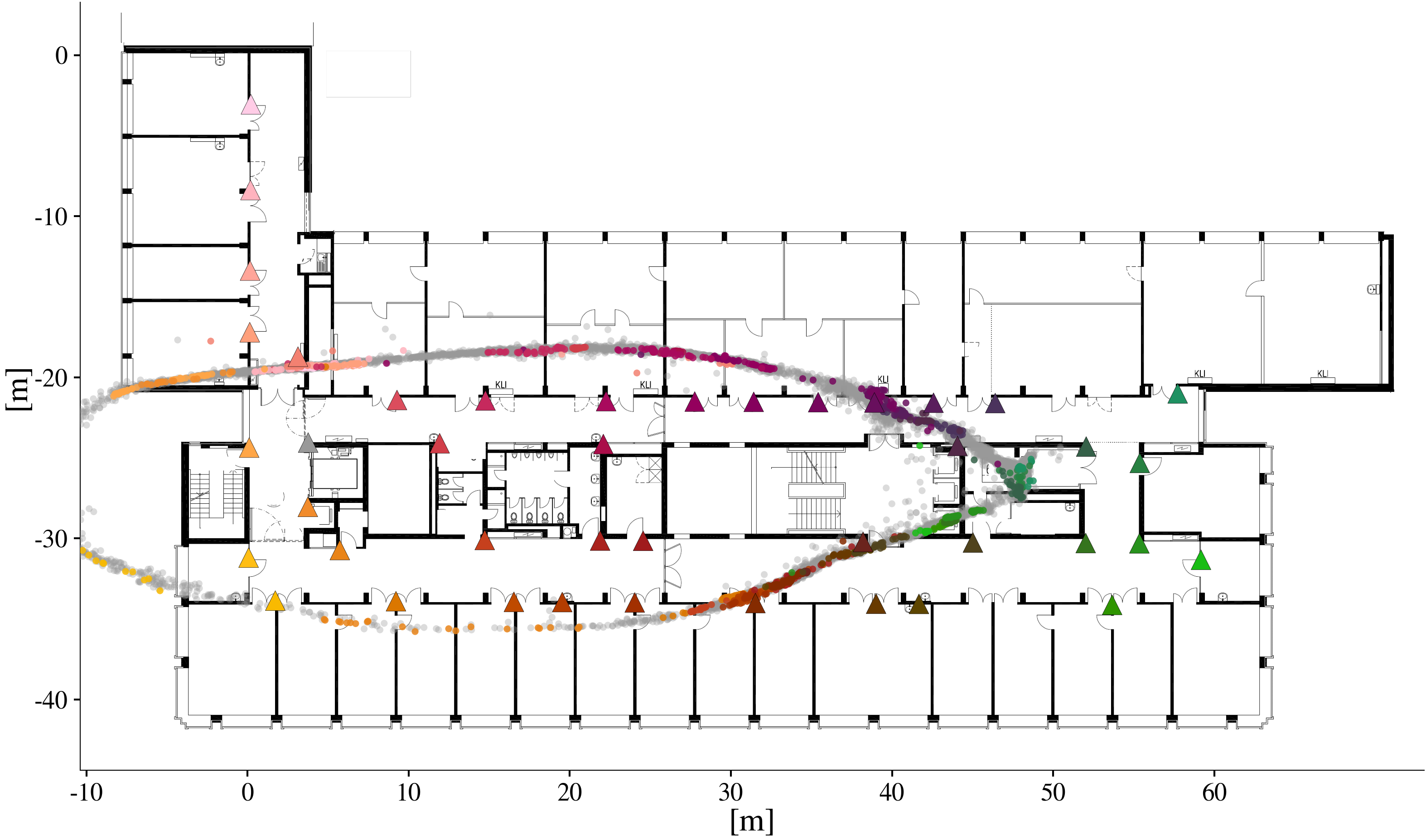}
    \label{fig:channel_chart_baseline_triplet}
  }
  \hfill
  \subfigure[]{
    \includegraphics[width=0.48\textwidth]{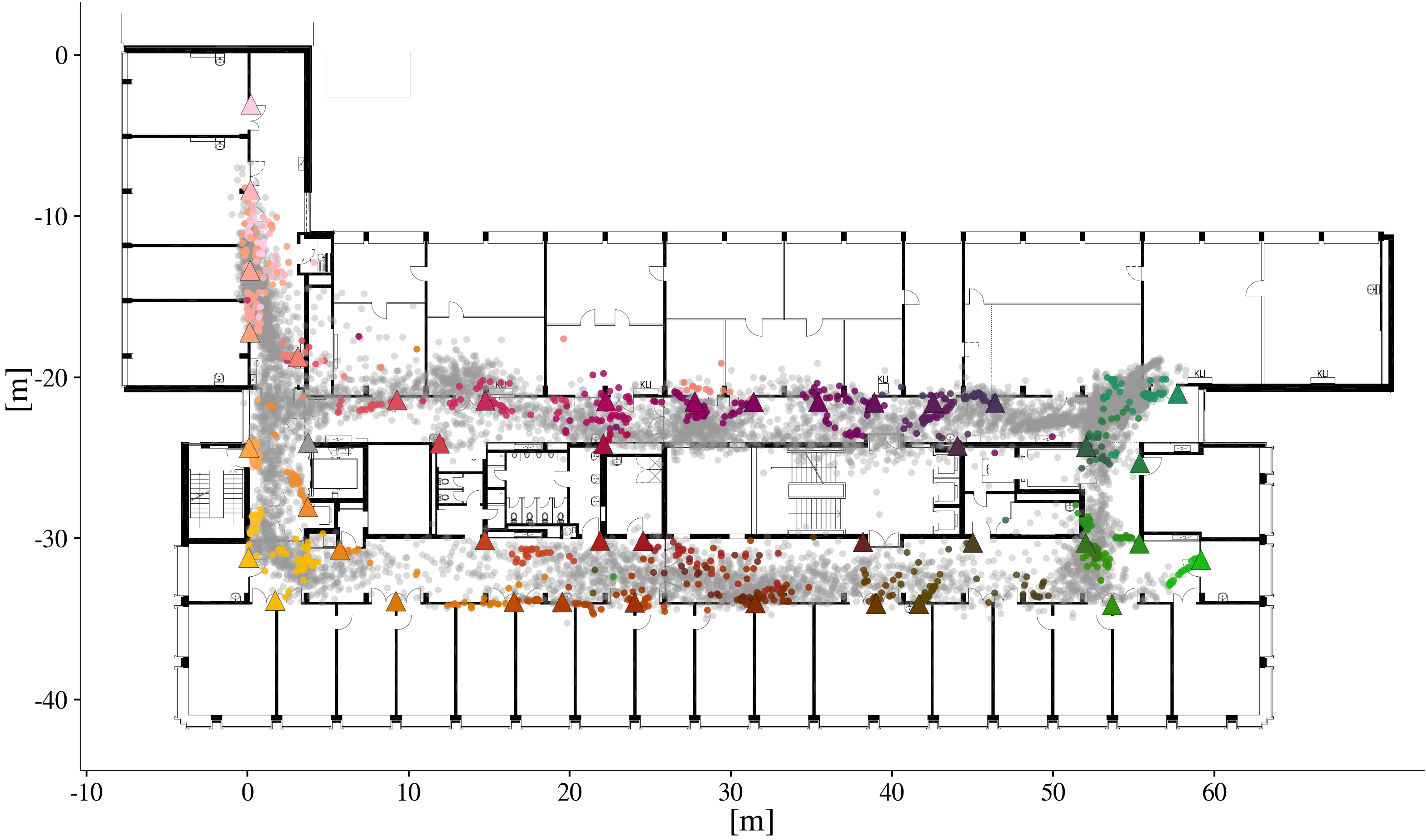}
    \label{fig:channel_chart_baseline_tripletMSE}
  }
  \caption{Position estimates of (a) the triplet-only baseline and (b) the triplet + anchor-vicinity MSE baseline for evaluation run \textit{A} (test set: first ten minutes of the measurement campaign). The markers and colors are the same as in \fref{fig:channel_chart_overlays}.}
  \label{fig:channel_chart_baselines}
\end{figure*}

\subsection{Baselines}
We evaluate two baselines, which are simplified versions of our CC pipeline, with the protocol of evaluation run \textit{A} (see \fref{sec:eval-protocol}).
\fref{fig:channel_chart_baselines} shows the resulting position estimates and \fref{tbl:positioning_performance} lists the positioning errors.
In contrast to our pipeline, we did not tune the loss weights, $\Tc$, and $\mu$ of the baselines with HPO but set them by hand, as detailed below.

\subsubsection{Triplet-Only}
The first baseline uses the pipeline from \fref{sec:cc_pipeline} with only the timestamp-based triplet loss, i.e., $\lambda_{\textnormal{Trip}}=1$ and $\lambda_{\textnormal{Vel}}=\lambda_{\textnormal{Anc}}=\lambda_{\textnormal{Inb}}=0$.
We set the time threshold to $\Tc=1.5\,$s and the triplet margin to $\mu=1.0\,$m$^2$.
All other parameters are as in \fref{tbl:training-hyperparameters}.
The resulting channel chart has an arbitrary scale and is not aligned with the measurement environment.
Hence, we compute an affine transform as in \cite[Sec.~IV-B4]{taner2025ccRealWorld} to align the channel chart with real-world coordinates.
\fref{fig:channel_chart_baseline_triplet} shows the resulting position estimates.
The positioning errors and the position estimates show that this baseline performs poorly even after the affine transform.
This result suggests that a purely self-supervised CC pipeline is not sufficient for accurate user positioning in our environment.

\subsubsection{Triplet + Anchor-Vicinity MSE}
The second baseline adds the anchor-vicinity MSE loss to the first baseline, i.e., $\lambda_{\textnormal{Trip}}=\lambda_{\textnormal{Anc}}=1$ and $\lambda_{\textnormal{Vel}}=\lambda_{\textnormal{Inb}}=0$.
As in the first baseline, $\Tc=1.5\,$s and $\mu=1.0\,$m$^2$, and all other parameters are as in \fref{tbl:training-hyperparameters}.
The positioning errors of this baseline are close to those of our pipeline.
However, the position estimates in \fref{fig:channel_chart_baseline_tripletMSE} scatter widely around the narrow hallways of the environment.
A comparison with \fref{fig:channel_chart_first10} indicates that our in-between anchor-area loss and our velocity-limit loss suppress this scatter, which likely yields position estimates that are closer to the true user trajectory.

\section{Conclusions}
We have proposed a user positioning framework that combines \WiFi CSI, CC, and a practical method for scalable reference-data collection.
We have also released the collected large-scale \WiFi CSI dataset and the full source code.
Experiments with real-world \WiFi CSI data from a COTS UE in a large hallway environment have shown the effectiveness of our framework.

Our framework achieves a mean positioning error of $2.64\,$m on a temporally held-out test set in the evaluated environment of about 60\,m by 30\,m, which can support indoor wayfinding and location-aware services.
The comparison with two simplified baselines has shown the value of our additional loss terms.
A triplet-only pipeline performs poorly for user positioning.
Adding only the anchor-vicinity MSE loss yields a comparable mean positioning error but position estimates that scatter around the hallways, which our velocity-limit loss and our in-between anchor-area loss appear to suppress.
We have also shown that, on the temporally held-out test set, reducing the number of anchor locations during training degrades positioning performance only marginally.

We identify the following two limitations of our evaluation.
First, ground-truth positions are available only at the anchor locations, so we measure the positioning error only there and not on the paths between them. The ablation study, however, indicates that our framework generalizes to anchor locations that are not used during training.
Second, the dataset stems from a single user with a single UE in a single environment.

There are several avenues for future work.
First, our CSI feature extraction is simple and leaves room for improvement.
For example, antenna-domain covariance features and other features that capture angle-of-arrival information could provide more informative inputs for ML-based positioning.
Second, all position estimates in this paper are single-shot estimates.
Filtering the sequence of position estimates, e.g., with a Kalman filter or a particle filter, could reduce the outliers and yield more natural user trajectories.

\balance
\bibliographystyle{IEEEtran}
\bibliography{bib/VIPabbrv,bib/confs-jrnls,bib/publishers,bib/my_bib}

\begin{thebibliography}{10}
\providecommand{\url}[1]{#1}
\csname url@samestyle\endcsname
\providecommand{\newblock}{\relax}
\providecommand{\bibinfo}[2]{#2}
\providecommand{\BIBentrySTDinterwordspacing}{\spaceskip=0pt\relax}
\providecommand{\BIBentryALTinterwordstretchfactor}{4}
\providecommand{\BIBentryALTinterwordspacing}{\spaceskip=\fontdimen2\font plus
\BIBentryALTinterwordstretchfactor\fontdimen3\font minus
  \fontdimen4\font\relax}
\providecommand{\BIBforeignlanguage}[2]{{%
\expandafter\ifx\csname l@#1\endcsname\relax
\typeout{** WARNING: IEEEtran.bst: No hyphenation pattern has been}%
\typeout{** loaded for the language `#1'. Using the pattern for}%
\typeout{** the default language instead.}%
\else
\language=\csname l@#1\endcsname
\fi
#2}}
\providecommand{\BIBdecl}{\relax}
\BIBdecl

\bibitem{yang2013fromRSSItoCSI}
Z.~Yang, Z.~Zhou, and Y.~Liu, ``From {RSSI} to {CSI}: Indoor localization via
  channel response,'' \emph{ACM Comput. Surv.}, vol.~46, no.~2, pp.
  25:1--25:32, Nov. 2013.

\bibitem{wu2013csiIndoorLocal}
K.~Wu, J.~Xiao, Y.~Yi, D.~Chen, X.~Luo, and L.~M. Ni, ``{CSI}-based indoor
  localization,'' \emph{{IEEE} Trans. Parallel Distrib. Syst.}, vol.~24, no.~7,
  pp. 1300--1309, Jul. 2013.

\bibitem{wang2017indoorLocalDeepLearning}
X.~Wang, L.~Gao, S.~Mao, and S.~Pandey, ``{CSI}-based fingerprinting for indoor
  localization: A deep learning approach,'' \emph{{IEEE} Trans. Veh. Technol.},
  vol.~66, no.~1, pp. 763--776, Jan. 2017.

\bibitem{studer2018cc}
C.~Studer, S.~Medjkouh, E.~Gönültaş, T.~Goldstein, and O.~Tirkkonen,
  ``Channel charting: Locating users within the radio environment using channel
  state information,'' \emph{IEEE Access}, vol.~6, pp. 47\,682--47\,698, Aug.
  2018.

\bibitem{dichasus2021}
F.~Euchner, M.~Gauger, S.~D\"orner, and S.~ten Brink, ``A distributed massive
  {MIMO} channel sounder for ``big {CSI} data''-driven machine learning,'' in
  \emph{Proc. Int. ITG Workshop Smart Antennas (WSA)}, Nov. 2021.

\bibitem{euchner2024espargos}
F.~Euchner and S.~ten Brink, ``{ESPARGOS}: Phase-coherent {WiFi} {CSI} datasets
  for wireless sensing research,'' in \emph{Proc. Kleinheubach Conf. (KH)},
  Sep. 2024.

\bibitem{zhang2026WiLocOutdoorWiFiBeaconDataset}
Y.~Zhang, L.~Chu, O.~G. Serbetci, J.~Gomez-Ponce, and A.~F. Molisch, ``{WiLoc}:
  Massive measured dataset of {Wi-Fi} channel state information with
  application to machine-learning based localization,'' in \emph{Proc. IEEE
  Conf. Comput. Commun. (INFOCOM)}, May 2026.

\bibitem{wiesmayr2025nvidia5gtestbed}
R.~Wiesmayr, F.~Zumegen, S.~Taner, C.~Dick, and C.~Studer, ``{CSI}-based user
  positioning, channel charting, and device classification with an {NVIDIA 5G}
  testbed,'' in \emph{Proc. Asilomar Conf. Signals, Syst., Comput.}, Oct. 2025.

\bibitem{zumegen2024wifiCSI}
F.~Zumegen and C.~Studer, ``A software-defined and distributed {Wi-Fi}
  channel-state information acquisition testbed,'' in \emph{Proc. Asilomar
  Conf. Signals, Syst., Comput.}, Oct 2024.

\bibitem{Ermolov2023imupos}
A.~Ermolov, S.~Kadambi, M.~Arnold, M.~Hirzallah, R.~Amiri, D.~S.~M. Singh,
  S.~Yerramalli, D.~Dijkman, F.~Porikli, T.~Yoo, and B.~Major, ``Neural {5G}
  indoor localization with {IMU} supervision,'' in \emph{Proc. IEEE Global
  Telecommun. Conf. (GLOBECOM)}, Dec. 2023.

\bibitem{choi2022sensorAidedWiFiBeaconPos}
J.~Choi, ``Sensor-aided learning for {Wi-Fi} positioning with beacon channel
  state information,'' \emph{{IEEE} Trans. Wireless Commun.}, vol.~21, no.~7,
  pp. 5251--5264, Jul. 2022.

\bibitem{zhao2025lofiVisonAidedLocal}
Z.~Zhao, T.~Chen, F.~Meng, Z.~Cai, H.~Li, X.~Li, and G.~Zhu, ``{LoFi}:
  Vision-aided label generator for {Wi-Fi} localization and tracking,'' in
  \emph{Proc. {IEEE} Global Commun. Conf. Workshops (GC Wkshps)}, Dec. 2025.

\bibitem{mueller2025neuralpositioningexternalreference}
\BIBentryALTinterwordspacing
T.-Y. Müller, F.~Zumegen, R.~Wiesmayr, E.~Gönültaş, and C.~Studer, ``Neural
  positioning without external reference,'' \emph{arXiv preprint
  arXiv:2511.16352}, Nov. 2025. [Online]. Available:
  \url{https://arxiv.org/abs/2511.16352}
\BIBentrySTDinterwordspacing

\bibitem{ahadi2026displacementCC}
M.~Ahadi, O.~Esrafilian, F.~Kaltenberger, and A.~Malik, ``{TDoA}-based
  self-supervised channel charting with {NLoS} mitigation,'' \emph{{IEEE}
  Trans. Mach. Learn. Commun. Netw.}, vol.~4, pp. 780--793, Apr. 2026.

\bibitem{junoh2024indoorLocalGANaugment}
S.~A. Junoh and J.-Y. Pyun, ``Enhancing indoor localization with
  semi-crowdsourced fingerprinting and {GAN}-based data augmentation,''
  \emph{{IEEE} Internet Things J.}, vol.~11, no.~7, pp. 11\,945--11\,959, Apr.
  2024.

\bibitem{han2024crowdbertSemiSupervPos}
Y.~Han, Z.~Li, Z.~Zhao, and T.~Braun, ``{CrowdBERT}: Crowdsourcing indoor
  positioning via semi-supervised {BERT} with masking,'' \emph{{IEEE} Internet
  Things J.}, vol.~11, no.~24, pp. 40\,100--40\,112, Dec. 2024.

\bibitem{xu2025enhancedfingerprintbasedpositioningpractical}
\BIBentryALTinterwordspacing
S.~Xu, J.~Jiang, W.~Yu, Y.~Gao, G.~Pan, S.~Mu, Z.~Ai, Y.~Gao, P.~Jiang, and
  C.-X. Wang, ``Enhanced fingerprint-based positioning with practical
  imperfections: Deep learning-based approaches,'' \emph{arXiv preprint
  arXiv:2509.01197}, Sep. 2025. [Online]. Available:
  \url{https://arxiv.org/abs/2509.01197}
\BIBentrySTDinterwordspacing

\bibitem{pulkkinen2011wifiRSSIisomapSemiSuperv}
T.~Pulkkinen, T.~Roos, and P.~Myllym{\"a}ki, ``Semi-supervised learning for
  {WLAN} positioning,'' in \emph{Proc. Int. Conf. Artif. Neural Netw. (ICANN)},
  Jun. 2011.

\bibitem{lei2019siameseNetwCCandPos}
E.~Lei, O.~Castañeda, O.~Tirkkonen, T.~Goldstein, and C.~Studer, ``Siamese
  neural networks for wireless positioning and channel charting,'' in
  \emph{Proc. Allerton Conf. Commun., Contr., Comput.}, Sep. 2019.

\bibitem{stahlke2023timeDistanceApproachCC}
M.~Stahlke, G.~Yammine, T.~Feigl, B.~M. Eskofier, and C.~Mutschler, ``Indoor
  localization with robust global channel charting: A time-distance-based
  approach,'' \emph{{IEEE} Trans. Mach. Learn. Commun. Netw.}, vol.~1, pp.
  3--17, Mar. 2023.

\bibitem{taner2025ccRealWorld}
S.~Taner, V.~Palhares, and C.~Studer, ``Channel charting in real-world
  coordinates with distributed {MIMO},'' \emph{{IEEE} Trans. Wireless Commun.},
  vol.~24, no.~9, pp. 7286--7300, Sep. 2025.

\bibitem{huang2019repConstrainedCC}
P.~Huang, O.~Castañeda, E.~Gönültaş, S.~Medjkouh, O.~Tirkkonen,
  T.~Goldstein, and C.~Studer, ``Improving channel charting with
  representation-constrained autoencoders,'' in \emph{Proc. IEEE Int. Workshop
  Signal Process. Advances Wireless Commun. (SPAWC)}, Jul. 2019.

\bibitem{Ferrand2020TripletCC}
P.~Ferrand, A.~Decurninge, L.~G. Ordoñez, and M.~Guillaud, ``Triplet-based
  wireless channel charting,'' in \emph{Proc. IEEE Global Telecommun. Conf.
  (GLOBECOM)}, Dec. 2020.

\bibitem{triplet_cc_tutorial}
P.~Stephan, ``Timestamp / triplet-based channel charting,''
  \url{https://dichasus.inue.uni-stuttgart.de/tutorials/tutorial/channelcharting/},
  2022, accessed: 2026-05-26.

\bibitem{paszke2019pytorch}
A.~Paszke, S.~Gross, F.~Massa, A.~Lerer, J.~Bradbury, G.~Chanan, T.~Killeen,
  Z.~Lin, N.~Gimelshein, L.~Antiga, A.~Desmaison, A.~K{\"o}pf, E.~Yang,
  Z.~DeVito, M.~Raison, A.~Tejani, S.~Chilamkurthy, B.~Steiner, L.~Fang,
  J.~Bai, and S.~Chintala, ``{PyTorch}: An imperative style, high-performance
  deep learning library,'' in \emph{Proc. Adv. Neural Inf. Process. Syst.
  (NeurIPS)}, Dec. 2019.

\bibitem{kingma2015adam}
D.~P. Kingma and J.~Ba, ``Adam: A method for stochastic optimization,'' in
  \emph{Proc. Int. Conf. Learn. Representations (ICLR)}, May 2015.

\bibitem{optuna_2019}
T.~Akiba, S.~Sano, T.~Yanase, T.~Ohta, and M.~Koyama, ``Optuna: A
  next-generation hyperparameter optimization framework,'' in \emph{Proc. {ACM}
  {SIGKDD} Int. Conf. Knowl. Discovery Data Mining (KDD)}, Jul. 2019.

\end{thebibliography}

\end{document}